\documentclass[showpacs,pra, onecolumn, preprintnumbers ,amsmath, amssymb, superscriptaddress, aps, nofootinbib]{revtex4-2}
\usepackage[utf8]{inputenc}
\DeclareUnicodeCharacter{202F}{\,}
\usepackage{color}
\usepackage{amsmath,amssymb}
\usepackage{booktabs} % for \toprule, \midrule and \bottomrule
\usepackage{pifont}% http://ctan.org/pkg/pifont
\usepackage{bbold}
\usepackage{float}
\usepackage{subfloat}
\usepackage[squaren]{SIunits}
\usepackage{xcolor}
\definecolor{RED}{RGB}{200,0,0} % REVTeX uppercases section headings
\usepackage[caption=false]{subfig}
\usepackage{tikz}
\usetikzlibrary{patterns} % required for patterned Feynman vertex
\usepackage{makecell}
\usepackage{graphicx} % Include figure files
\graphicspath{{Figures2/}}

\newcommand{\safeincludegraphics}[2][]{%
  \IfFileExists{Figures3/#2.pdf}{\includegraphics[#1]{Figures3/#2.pdf}}{%
  \IfFileExists{Figures3/#2.png}{\includegraphics[#1]{Figures3/#2.png}}{%
  \IfFileExists{Figures3/#2.jpg}{\includegraphics[#1]{Figures3/#2.jpg}}{%
  \IfFileExists{Figures3/#2.jpeg}{\includegraphics[#1]{Figures3/#2.jpeg}}{%
  \fbox{\parbox[c][4cm][c]{0.85\linewidth}{\centering
  Missing figure: \texttt{\detokenize{#2}}\\[2mm]
  Put the image in the \texttt{Figures3/} folder.}}}}}}}
\usepackage{dcolumn}  % Align table columns on decimal point
\usepackage{bm}       % bold math
\usepackage{multirow} % Table functions
\usepackage{placeins}% For making floats not move around everywhere
\usepackage[colorlinks]{hyperref}
\usepackage{mathtools}
\usepackage{appendix}

\newcommand{\rr} {\color{red}}

\newcommand{\bb} {\color{blue}}

\begin{document}
	\title{Hadrons without quarks}
		%: structure from spectral polynomials with mass points}

\date{\today}

\author{A. D. Alhaidari}
\email{haidari@sctp.org.sa}

\affiliation{Saudi Center for Theoretical Physics, P.O.~Box 32741, Jeddah 21438, Saudi Arabia}

\author{Ahmed Jellal}
\email{a.jellal@ucd.ac.ma (Corresponding author)}
\affiliation{Laboratory of Theoretical Physics, Faculty of Sciences, Choua\"ib Doukkali University, PO Box 20, 24000 El Jadida, Morocco}
%\affiliation{Canadian Quantum  Research Center, 204-3002 32 Ave Vernon,  BC V1T 2L7,  Canada}

%\noindent Within the recently proposed structure-inclusive algebraic formulation of quantum
%field theory (SAQFT), hadrons are described without the need for quarks, gluons, color charges,
%or QCD. We use a non-perturbative algebraic method within SAQFT to account for a scattering
%process that could change the structure of hadrons using a conventional interaction Lagrangian
%of the Yukawa-type. The formulation is used to study a hypothetical but physically relevant
%{\bb  model, with full numerical verification of the algebraic scheme.}

 \begin{abstract}
 	Quarks have never been observed in isolation, yet the standard description of hadrons rests on quarks, gluons, color charge, and the machinery of QCD. Here we show that hadrons can be described with none of that. Within the recently proposed structure-inclusive algebraic formulation of quantum field theory (SAQFT), a particle is faithfully represented by a set of orthogonal polynomials in the energy, called the “spectral polynomials”. The internal structure of a particle is carried by the discrete “mass points” in the polynomials’ spectrum, although this mathematical term does not imply the existence of a corresponding physical mass. Thus, a hadron is an elementary field consisting of spectral modes with a mix of continuous and discrete parts. Consequently, to describe hadrons there is no need to postulate constituent particles like quarks; mass points will do the job. What is required is just to come up with a scheme within SAQFT in which a collision can change the  number of mass points in the discrete spectrum of the associated spectral polynomials. We do that using a non-perturbative algebraic scheme built on a conventional Yukawa-type interaction Lagrangian. We apply the scheme to a hypothetical but physically relevant model in which a baryon–antibaryon pair annihilates into a neutral scalar meson. For spectral polynomials, we use the continuous dual Hahn orthogonal polynomials with three and two mass points, respectively. 
% 	Our calculation does not fix the collision energy or the vertex function of the model. Hence, physical selection rule must come from experiments such as baryon-meson resonance measurement. 
 	The framework is inherently free of divergences and opens a concrete, testable route to the structure of hadrons.
\end{abstract}

\maketitle

\begin{center}
\emph{\bb \sf Dedicated to the memories of our friend, the late Christian Fronsdal, who was passionate
about sailing his self-built trimaran and playing Go as well as doing mathematical physics}
\end{center}

\section{Introduction}

Up to date, the large volume of experimental results in high energy physics indicate that
leptons, like electrons and muons, are structureless particles. On the other hand, measurement
of the magnetic moment of the proton in the 1930s~\cite{1,2,3} found that it was roughly three
times larger than expected for a point-like spin-$\tfrac12$ Dirac particle, hinting that the
proton was not elementary (i.e., it has an internal structure). Moreover, in several elastic
scattering experiments in the 1950s~\cite{4,5,6,7}, high-energy electrons were fired at protons,
showing that its charge and magnetic densities were spread out over a finite radius of about
$0.8$ fermi rather than concentrated at a single point. Additionally, the SLAC-MIT series of
deep inelastic scattering experiments using the linear accelerator at Stanford in the late
1960s~\cite{8,9,10,11}, $20\,$GeV electrons were fired at liquid hydrogen and deuterium targets.
Instead of bouncing off smoothly as expected for a soft charge distribution, electrons deflected
at unexpectedly wide angles. These experimental results assert that protons and neutrons have
internal structure which needs to be accounted for. These results were compatible with the
prevailing theoretical models at the time that hadrons are composite particles made up of
elementary constituents called partons (as proposed and named by Feynman~\cite{12}) or quarks
(as proposed and named by Gell-Mann~\cite{13} and others). The latter model enjoyed more
popularity and support within the physics community and the associated theory of Quantum
Chromodynamics (QCD) that accounts for the interaction among quarks was born.

Despite intense experimental efforts from the late 1960s through the 1980s~\cite{17,18,19,20},
no isolated free quark has ever been observed. As a result, the physics community had to decide
whether to abandon the quark model and QCD altogether or to come up with creative solutions to
the quark separation problem within QCD. The latter choice provided the direct empirical
foundation for the strong nuclear force, the concept of color confinement, and asymptotic
freedom~\cite{21,22,23}. It led to the realization that the strong force potential between two
quarks, which is mediated by colored gluons, increases linearly with distance. Attempting to
pull a quark out of a hadron pumps potential energy into the gluon field between them. Long
before the quark can be separated, the energy density in the gluon field becomes large enough to
create a new quark-antiquark pair from the vacuum. The original hadron simply splits into two
color-neutral hadrons -- a process known as ``hadronization''.

In the absence of an observed quark, the hadron picture described above justifiably encourages
one to proclaim that color charges, quarks, and the construct of QCD are susceptible to
challenges by arguably viable alternatives. We believe that Structural Algebraic Quantum Field
Theory (SAQFT), which was introduced recently~\cite{24,25,26}, is such an alternative that is
endowed with physical consistency, mathematical rigor, and natural appeal. Additionally, the
theory is inherently divergence-free, thus removing the need for the notorious process of
renormalization~\cite{26}. All quantum fields in SAQFT are constructed as an infinite sum of
discrete spectral modes over the entire energy spectrum of the corresponding particle (see
Section~2 below and Appendix~A). Quantum fields are created, annihilated, propagated and coupled
on the level of individual spectral modes. Moreover, an elementary particle in SAQFT is
faithfully represented by a complete set of orthogonal polynomials in the energy,
$\{p_n(z)\}_{n=0}^{\infty}$, called the spectral polynomials with $z$ being an energy-dependent
spectral parameter. The norm of the $n$th spectral mode of the quantum field is proportional to
the spectral polynomial of degree $n$. If the spectrum of the polynomial is purely continuous
(e.g., the Hermite and Laguerre polynomials) then the associated particle is structureless.
However, if it is a mix of continuous and discrete spectra (e.g., the Wilson and the continuous
dual Hahn polynomials) then the associated particle has a structure that corresponds to the
discrete part of the spectrum. In the mathematics literature on special functions and orthogonal
polynomials, the discrete points of the spectrum are referred to as ``mass points'' or ``point
masses''~\cite{27,28,29,30}. Yet, this mathematical term does not imply the existence of a corresponding physical mass. Consequently, the structure of an elementary particle (like
hadrons) in this picture does not require postulating constituent particles like quarks or
partons. One only needs to come up with a mechanism within SAQFT that could change the structure
of hadrons. That is, one needs to develop a mechanism whereby spectral polynomials change the
discrete part of their spectra (i.e., change the number of mass points). In Section~\ref{SCM}, we accomplish that by employing a
non-perturbative scheme in an illustrative hypothetical model {using} a conventional
interaction Lagrangian of the Yukawa-type. This model may not be unique. Eventually, one should
be searching for the model that is compatible with the observed selection rule(s) for structural
changes in hadrons. As demonstration, we use the developed scheme in Section~\ref{NR} to study a
hypothetical but physically relevant model. We conclude in Section~\ref{CC} with some relevant remarks.

\section{Structure Changing Model}\label{SCM}

Using well-established mathematical identities for the expansion of the two-variable exponential
function $e^{ixy}$ and the Bessel function $J_\nu(x)$, we were able to write the plane wave
$e^{i\vec{k}\cdot\vec{r}}$ that appears in the representation of quantum fields in conventional
QFT as an infinite point-wise convergent series (see Appendix~\ref{APPA} in Ref.~\cite{26}). That is, we
can write
\begin{equation}\label{eq1}
e^{i\vec{k}\cdot\vec{r}}=e^{{\rm{i}}\kappa r\cos \theta }= 2\sqrt{2\pi}\,e^{-\frac12(y+z)}
\sum_{n,\ell=0}^{\infty}\frac{i^\ell\left(\ell+\frac12\right)(-1)^n n!}{\Gamma\!\left(n+\ell+\frac32\right)}
C_\ell^{\frac12}(\cos\theta)\,(yz)^{\ell/2}L_n^{\ell+\frac12}(y)L_n^{\ell+\frac12}(z),
\end{equation}
where $\kappa=|\vec{k}|$, $\cos\theta=\hat{k}\cdot\hat{r}$, $C_\ell^{\frac12}$ is the Gegenbauer
(ultraspherical) polynomial, and $L_n^{\ell+\frac12}$ is the Laguerre polynomial whose argument is
$y=\lambda^2r^2$ and $z=\kappa^2/\lambda^2$ with $\lambda$ being a universal scale parameter of
mass/energy dimension. Subsequently, we substitute (\ref{eq1}) in the Fourier  integral of the free
quantum field associated with a scalar particle in conventional QFT whose positive-energy
component reads as follows
\begin{equation}\label{eq2}
\Phi(t,\vec{r})=\frac{1}{(2\pi)^{3/2}}\int\frac{d^3\vec{k}}{\sqrt{2E}}\,
e^{-iEt}\,e^{i\vec{k}\cdot\vec{r}}\,a(\vec{k}),
\end{equation}
where we have adopted the relativistic units $\hbar=c=1$. As a result, we could rewrite \eqref{eq2} as a
Fourier expansion in the energy rather than linear momentum as follows
\begin{equation}\label{eq3}
\Phi(t,\vec{r})=\int dE\,\sqrt{2E}\left(\sum_{n,\ell=0}^{\infty}p_n^\ell(z)\,\phi_n^\ell(\vec{r})\right)
e^{-iEt}a^\ell(E),
\end{equation}
where we have used the energy-momentum relation for free particles, $E^2=\kappa^2+M^2$, to write
$\kappa\,d\kappa=E\,dE$ and defined
\begin{align}\label{eq4}
&p_n^\ell(z)=(-1)^n\sqrt{\frac{n!}{\left(\ell+\frac32\right)_n}}\;L_n^{\ell+\frac12}(z),
\\
&
\phi_n^\ell(\vec{r})=i^\ell\sqrt{\frac{\lambda\left(\ell+\frac12\right)n!}{\pi\,\Gamma\!\left(n+\ell+\frac32\right)}}\,
C_\ell^{\frac12}(\cos\theta)\,y^{\ell/2}e^{-y/2}L_n^{\ell+\frac12}(y),
\label{eq5}
\end{align}
and employed a well-defined energy-dependent map $a(\vec{k})\mapsto a^\ell(E)$~\cite{26}.
Consequently, the new equivalent representation of the quantum field in SAQFT given by \eqref{eq3}
is constructed as an infinite discrete sum of excitations $e^{-iEt}\phi_n^\ell(\vec{r})$ (the
spectral modes) over the entire energy spectrum.

Note that the conventional QFT representation  \eqref{eq2} and SAQFT representation \eqref{eq3} correspond to
structureless particles since the wave equation solution $e^{i\vec{k}\cdot\vec{r}}$ for real
$\vec k$ and the Laguerre polynomials $L_n^\ell(z)$ for $z\ge0$ are associated with continuous
spectra. However, this is not the only solution of the free wave equation. We have shown in
\cite{24,25,26} that the general solution of the free wave equation could be associated with
spectral polynomials that have mixed spectra consisting of discrete as well as continuous
components like the Wilson polynomial and the continuous dual Hahn polynomial.

Due to the relevance of scalars and spinors in our proposed model below, we show in the
Appendices how to construct these quantum fields in SAQFT with and without structure. In
Ref.~\cite{26}, we do the same but for massless and massive vector fields (e.g., the photon and
vector meson). The positive-energy component of the free quantum field for a scalar particle
with structure (e.g., a scalar meson) reads as follows
\begin{equation}\label{eq6}
\Phi(t,\vec{r})=\int_{0}^{\infty}\frac{\lambda^2 dz}{\sqrt{2E}}
\left(\sum_{n=0}^{\infty}p_n(z)\phi_n(\vec{r})\right)e^{-iEt}a(E)
+\sum_{j=0}^{N}\left(\sum_{n=0}^{\infty}p_n(z_j)\phi_n(\vec{r})\right)e^{-iE_jt}a^j,
\end{equation}
where $N$ is an odd integer associated with a structure of size $N+1$, which is equal to the
number of ``mass points'' $\{z_j\}_{j=0}^{N}$ in the spectrum of the polynomial $p_n(z)$. The
continuous and discrete field operators $a(E)$ and $a^j$ are bosonic and satisfy a commutation
algebra. For details and definition of terms, please refer to Appendices~\ref{APPA} and~~\ref{APPB}. The spectral
polynomial $p_n(z)$ satisfies the generalized orthogonality relation (\ref{B1}) and has a spectrum with a mix
of continuous and discrete parts. Our choice for this spectral polynomial is the three-parameter
continuous dual Hahn orthogonal polynomial given in Appendix~\ref{APPE} by Eq.~(\ref{E1}) with $N$ being the
largest integer less than $-\mu$. On the other hand, for the spinor particle with structure
(e.g., a baryon), the positive-energy component of the corresponding quantum field becomes
\begin{equation}\label{eq7}
\Psi(t,\vec{r})=\int_{0}^{\infty}\frac{\lambda^2 dz}{{\sqrt{2E}}}
\left(\sum_{n=0}^{\infty}q_n(z)\chi_n(\vec{r})\right)e^{-iEt}b(E)
+\sum_{j=0}^{N}\left(\sum_{n=0}^{\infty}q_n(z_j)\chi_n(\vec{r})\right)e^{-iE_jt}b^j,
\end{equation}
where $N$ is an even integer { (the measure $\lambda^2dz/\sqrt{2E}=\sqrt{2E}\,dE$)}. %is the same as in (C2) and (D2); the source had $\sqrt{E}$)}. 
The continuous and discrete field operators $b(E)$ and $b^j$ are
fermionic and satisfy an anti-commutation algebra. For details and definition of terms, please
refer to Appendices~~\ref{APPC} and~~\ref{APPD}. The spectral polynomial $q_n(z)$ satisfies the generalized
orthogonality (\ref{D1}) and has a mix of continuous and discrete spectra. Here too, our choice for
this polynomial is the three-parameter continuous dual Hahn polynomial given in Appendix~~\ref{APPE} by
Eq.~(\ref{E1}) with $N$ being the largest integer less than $-\mu$.

In this study, we consider a scattering scenario where the spinor particle and its antiparticle
collide and a neutral scalar is produced. For example, proton-antiproton (or {neutron-antineutron})
beams collide producing a neutral scalar meson (e.g., the pion $\pi^0$). Our proposed Lagrangian
model for this scenario is the conventional Yukawa-type nonlinear interaction between a scalar
and a spinor. The interaction Lagrangian density of the model is written as
\begin{equation}\label{eq8}
\mathcal{L}_I=\eta\bullet\left[\Phi\left(\overline{\Psi}\Psi\right)\right],
\end{equation}
where $\Phi$ is the scalar, $\Psi$ is the spinor and $\eta$ is a dimensionless coupling tensor
of rank three that couples individual spectral modes. This interaction Lagrangian resembles that
of Quantum Electrodynamics (QED) where the scalar is replaced by the structureless massless
gauge field $A_\mu$ (the photon):
\begin{equation}\label{eq9}
\mathcal{L}_{QED}=\eta\bullet\left[A_\mu\left(\overline{\Psi}\gamma^\mu\Psi\right)\right].
\end{equation}
Variation of the action\footnote{The action is the space-time integral of the sum of the free and interaction Lagrangian densities:  $\mathcal{L}=\mathcal{L}_0+\mathcal{L}_I$.} 
with respect to the quantum
fields gives the corresponding wave equations. Consequently, we obtain the following equations
for the scalar and spinor, respectively:
\begin{align}
&\left(\partial_t^2-\vec{\nabla}^2+M^2\right)\Phi(t,\vec{r})+\eta\bullet\left[\overline{\Psi}(t,\vec{r})\Psi(t,\vec{r})\right]=0,\label{eq10a}\\
&\left(i\gamma^0\partial_t+i\vec{\gamma}\cdot\vec{\nabla}-\mathcal{M}\right)\Psi(t,\vec{r})+\eta\bullet\left[\Phi(t,\vec{r})\Psi(t,\vec{r})\right]=0,
\label{eq10b}
\end{align}
where $M$ and $\mathcal{M}$ are the rest masses of the scalar (meson) and spinor (baryon). The
first part of these equations, which corresponds to the free Klein-Gordon and free Dirac
equations, gives a three-term recursion relation. If the energy of the incoming spinors is $E$
then energy-momentum conservation dictates that the outgoing scalar will have an energy $2E$.
Figure~1 represents the zero-order Feynman diagram for this scattering channel with the bare
energy-independent vertex $\eta$. The scalar/spinor propagator is indicated by a dashed/solid
line. Figure~2 is a reproduction of Figure~1 that includes all orders of the interaction showing
the energy-dependent vertex function $\Gamma(z)$ (the dressed vertex) as a large circle.
We assign the spectral parameter $z$ and $y$ to the spinors and scalar, respectively. Thus, we
can write $\lambda^2 z=E^2-\mathcal{M}^2$ and $\lambda^2 y=4E^2-M^2$. The question that we are
attempting to answer in this study is the following:

\begin{quote}
{``For a given choice of colliding spinors (baryon-antibaryon), at what collision energy
$E$ and with what vertex function $\Gamma (z)$ will a specified scalar (a neutral meson) be
produced? Is the answer unique?''}
\end{quote}

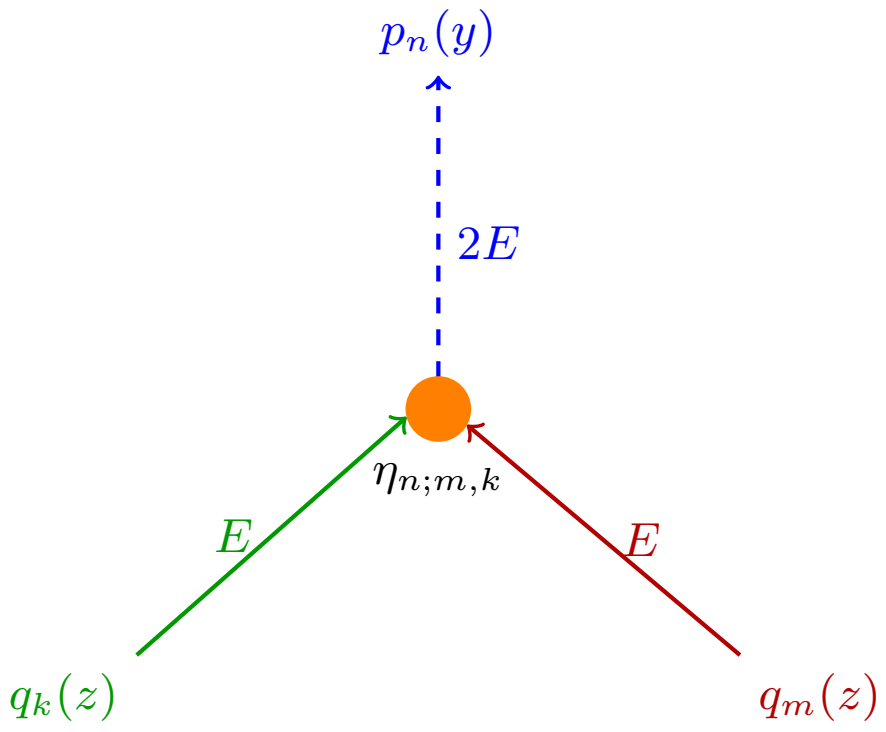
\begin{figure}[h]
	\centering
	\begin{tikzpicture}[scale=1.05]
		\draw[dashed,thick,blue,->] (0,0) -- (0,2.1) node[midway,right,text=blue]{$2E$} node[above,text=blue]{$p_n(y)$};
		\draw[thick,green!60!black,<-]  (-0.2,-0.05) -- (-1.9,-1.55) node[midway,left,text=green!60!black]{$E$} node[below left,text=green!60!black]{$q_k(z)$};
		\draw[thick,red!70!black,<-] (0.18,-0.1) -- (1.9,-1.55) node[midway,right,text=red!70!black]{$E$} node[below right,text=red!70!black]{$q_m(z)$};
		\filldraw[orange] (0,0) circle (0.2) node[below =7pt,black]{$\eta_{n;m,k}$};
%\draw[thick,red!70!black,<-] (0.22,0.18) -- (1.9,-1.55)
%node[midway,right,text=red!70!black]{$E$}
%node[below right,text=red!70!black]{$q_m(z)$};
	\end{tikzpicture}
	\caption{Incoming baryons with energy $E$ and an outgoing meson with energy $2E$. The bare
		energy-independent interaction vertex is $\eta$. The propagator of the baryon/meson is a
		solid/dashed line.}
\end{figure}

\begin{figure}[h]
	\centering
	\begin{tikzpicture}[scale=1.05]
		\draw[dashed,thick,blue,->] (0,0.62) -- (0,2.1) node[midway,right,text=blue]{$2E$} node[above,text=blue]{$p_n(y)$};
		\draw[thick,green!60!black,<-] (-0.5,-0.4) -- (-1.9,-1.55) node[midway,left,text=green!60!black]{$E$} node[below left,text=green!60!black]{$q_k(z)$};
		\draw[thick,red!70!black,<-] (0.5,-0.4) -- (1.9,-1.55) node[midway,right,text=red!70!black]{$E$} node[below right,text=red!70!black]{$q_m(z)$};
		\draw[pattern=north east lines,pattern color=orange,thick,fill=orange!25,draw=orange!80!black] (0,0) circle (0.65);
		\node at (0,0) {$\Gamma_{n;m,k}(z)$};
	\end{tikzpicture}
	\caption{A reproduction of Figure~1 but with the full energy-dependent vertex function
		$\Gamma(z)$ shown as a large solid circle.}
\end{figure}
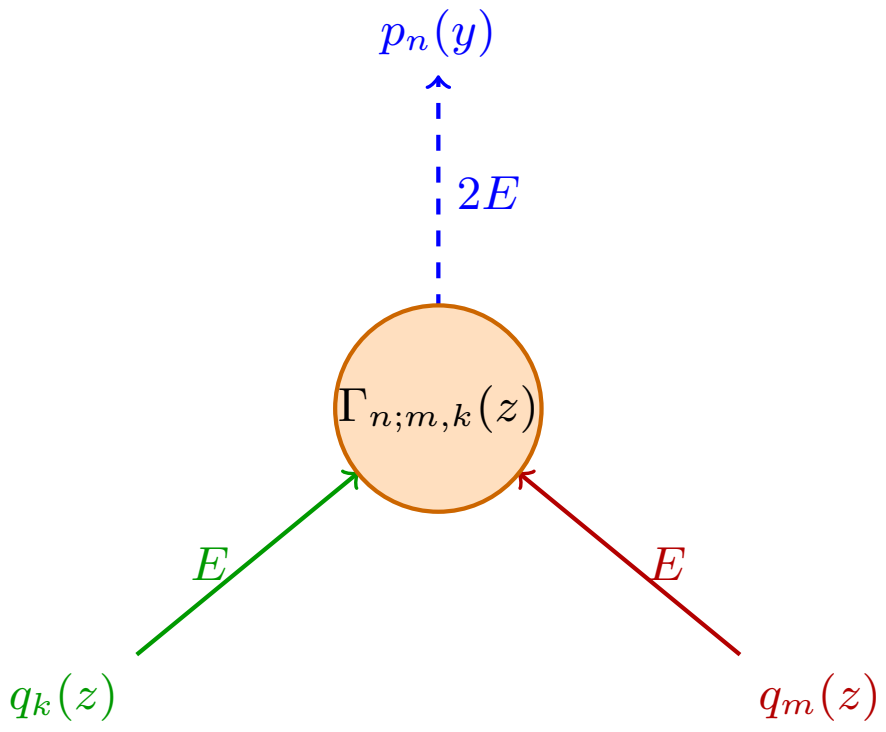

%\begin{figure}[h]
%\centering
%\begin{tikzpicture}[scale=1.05]
%\draw[dashed,thick,->] (0,0) -- (0,2.1) node[midway,right]{$2E$} node[above]{$p_n(y)$};
%\draw[thick,->] (0,0) -- (-1.9,-1.55) node[midway,left]{$E$} node[below left]{$q_k(z)$};
%\draw[thick,<-] (0,0) -- (1.9,-1.55) node[midway,right]{$E$} node[below right]{$q_m(z)$};
%\filldraw[black] (0,0) circle (0.09) node[below right=2pt]{$\eta_{n;m,k}$};
%\end{tikzpicture}
%\caption{Incoming baryons with energy $E$ and an outgoing meson with energy $2E$. The bare
%energy-independent interaction vertex is $\eta$. The propagator of the baryon/meson is a
%solid/dashed line.}
%\end{figure}

%\begin{figure}[h]
%\centering
%\begin{tikzpicture}[scale=1.05]
%\draw[dashed,thick,->] (0,0.62) -- (0,2.1) node[midway,right]{$2E$} node[above]{$p_n(y)$};
%\draw[thick,->] (-0.5,-0.4) -- (-1.9,-1.55) node[midway,left]{$E$} node[below left]{$q_k(z)$};
%\draw[thick,<-] (0.5,-0.4) -- (1.9,-1.55) node[midway,right]{$E$} node[below right]{$q_m(z)$};
%\draw[pattern=north east lines,thick] (0,0) circle (0.55);
%\node at (0,0) {$\Gamma_{n;m,k}(z)$};
%\end{tikzpicture}
%\caption{A reproduction of Figure~1 but with the full energy-dependent vertex function
%$\Gamma(z)$ shown as a crosshatched circle.}
%\end{figure}

To simplify the calculation in our hypothetical model, we consider neutral particles (e.g., $n+\bar n \rightarrow \pi^0$) and a
single spinor component. Thus, the outgoing scalar with structure (the neutral meson) is
associated with the spectral polynomial $\{p_n(y)\}$ whose algebraic equation that corresponds
to \eqref{eq10a} becomes:
\begin{equation}\label{eq12}
y\,p_n(y)=\tilde{\alpha}_n p_n(y)+\tilde{\beta}_{n-1}p_{n-1}(y)+\tilde{\beta}_n p_{n+1}(y)
+\sum_{m,k=0}^{\infty}\Gamma_{n;m,k}(z)\,q_m(z)q_k(z),
\end{equation}
where $\{\tilde{\alpha}_n,\tilde{\beta}_n\}$ are arbitrary recursion coefficients that are
different from those associated with the spectral polynomial $\{p_n(y)\}$. The spectral
parameter $z$ is related to $y$ as $z=\frac14 y+m_0$, where\footnote{Note that $E^2 \geq{\cal M}^2$ and therefore $\lambda^2 y =4E^2-M^2\geq 4{\cal M}^2 - M^2$, implying $\frac{y}{4}\geq  \frac{{\cal M}^2 -\frac{M^2}{4}}{\lambda^2}$.}
\begin{equation}\label{eq13}
m_0=\frac{M^2-4\mathcal{M}^2}{4\lambda^2}.
\end{equation}
Since this is a linear relation, then any polynomial of degree $n$ in $z$ can be expressed as a
sum of $\{p_l(y)\}_{l=0}^{n}$ using the connection formulas in orthogonal
polynomials~\cite{27,28,29,30,31}. Therefore, we can write
\begin{equation}\label{eq14}
q_m(z)q_k(z)=\sum_{l=0}^{m+k}\mathbf{d}_{m,k;l}\,p_l(y).
\end{equation}
To calculate the expansion coefficients $\{d_{m,k;l}\}$, we can use Theorem~2 in~\cite{31} and
write
\begin{equation}\label{eq15}
d_{m,k;l}=\left[q_m\!\left(\tfrac14 J'+m_0{\mathbb I}\right)q_k\!\left(\tfrac14 J'+m_0 {\mathbb I}\right)\right]_{0,l}
=\mathbf{d}_{k,m;l},
\end{equation}
where ${\mathbb I}$ is the unit matrix and $J'$ is the Jacobi matrix associated with the polynomial
$p_n(y)$. That is, $J'$ is the infinite tridiagonal symmetric matrix whose elements are
$J'_{n,n}=\alpha'_n$ and $J'_{n,n+1}=J'_{n+1,n}=\beta'_n$, where
$\{\alpha'_n,\beta'_n\}$ are given by Eq.~(\ref{E2}) in Appendix~\ref{APPE} but with $\{\mu,\sigma,\tau\}$
being replaced by the meson parameters $\{\mu',\sigma',\tau'\}$. For numerical calculation,
however, $J'$ is truncated to a finite matrix whose size must be greater than
$\frac12(m+k+l)$ for accurate evaluation of $\{d_{m,k;l}\}$. Another method for calculating
these coefficients, which is more suitable for large indices, is to use Gauss quadrature
integral approximation (see, for example, Ref.~\cite{32}) as explained in Appendix~F and given
by Eq.~(\ref{F3}). Substituting {\eqref{eq14} into \eqref{eq12}}, we obtain the following equivalent matrix wave
equations
\begin{equation}\label{eq16}
y\,\big|p(y)\big\rangle=\tilde{J}\,\big|p(y)\big\rangle+\Lambda(z)\,\big|p(y)\big\rangle,
\end{equation}
where $\tilde{J}$ is the arbitrary  tridiagonal symmetric matrix whose elements are
$\tilde{J}_{n,n}=\tilde{\alpha}_n$ and $\tilde{J}_{n,n+1}=\tilde{J}_{n+1,n}=\tilde{\beta}_n$.
The elements of the matrix $\Lambda$ are
\begin{equation}\label{eq17}
\Lambda_{n,l}(z)=\sum_{m,k=0}^{\infty}\Gamma_{n;m,k}(z)\,\mathbf{d}_{m,k;l}\;.
\end{equation}
After the interaction/collision, the scattered scalar meson is free as it is collected at the
detector. Its corresponding spectral polynomials $\{p_n(y)\}$ must satisfy a three-term
recursion relation that reads
\begin{equation}\label{eq18}
y\,\big|p(y)\big\rangle:=J'\,\big|p(y)\big\rangle.
\end{equation}
Comparing the matrix wave equations {\eqref{eq16} to \eqref{eq18}}, we conclude that
$J'=\tilde{J}+\Lambda(z)$, dictating that for a proper energy $E$ (or spectral parameter $z$)
 {$\Lambda(z)$} is a tridiagonal symmetric matrix which is identical to $J'-\tilde{J}$.
%  { ($\Gamma(z)$ is a rank-three tensor; it is $\Lambda(z)$ of~\eqref{eq17} that is tridiagonal)}.
Therefore, the following conditions must be satisfied for a fixed energy $E$ (i.e., spectral
parameter $z$) and matrix $\tilde{J}$
\begin{equation}\label{eq19}
\sum_{m,k=0}^{\infty}\Gamma_{n;m,k}(z)\,\mathbf{d}_{m,k;l}=\left(J'-\tilde{J}\right)_{n,l}.
\end{equation}

In the following section, we outline a procedure to obtain the vertex function $\Gamma(z)$  for a simplified model that answers the question posed above.

\section{Numerical Results}\label{NR}

We have seen in Ref.~\cite{26} that the coupling tensor in a similar model diminishes 
rapidly for higher spectral modes. Moreover, coupling depends on the parameters of the spectral
polynomials associated with all interacting particles. For the current model, this means that:
\begin{enumerate}
\item For a large value of any of the indices $\{n,m,k\}$, $\Gamma_{n;m,k}(z)\to0$, and
\item The vertex function $\Gamma_{n;m,k}(z)$ depends on the spectral polynomial parameters
$\{\mu,\sigma,\tau,\mu',\sigma',\tau'\}$ (alternatively, it depends on $\{\alpha_n,\beta_n,\alpha'_n,\beta'_n\}$).
\end{enumerate}
Consequently, Eq.~\eqref{eq17} implies that $\Lambda(z)$ depends on $\{\mu,\sigma,\tau,\mu',\sigma',\tau'\}$ or
$\{\alpha_n,\beta_n,\alpha'_n,\beta'_n\}$ and $\Lambda_{n,l}\to0$ for large indices since the linearization coefficients
$\{d_{m,k;l}\}$ are finite. More precisely, the coefficients $d_{m,k;l}$ grow very rapidly  with $m$ and $k$, so $\Lambda_{n,l}\to0$
requires that $\Gamma_{n;m,k}$ 
decay very fast as shown in Appendix~\ref{APPG}.
%to decay faster than they grow; this is the case for the solution constructed in Appendix~\ref{APPG}}.
For finite indices, we define the real square symmetric matrices $\{T_n,D_n\}$ by their elements as
\begin{subequations}\label{eq20}
\begin{align}
\left(T_n\right)_{m,k}&:=\Gamma_{n;m,k}(z),\label{eq20a}\\
\left(D_l\right)_{m,k}&:=d_{m,k;l},\label{eq20b}
\end{align}
\end{subequations}
then Eq.~\eqref{eq19} becomes
\begin{equation}\label{eq21}
\mathrm{Tr}\left(T_nD_l\right)=\Delta_{n,l},
\end{equation}
where $\Delta=J'-\tilde J$ is an \emph{arbitrary} but real symmetric tridiagonal matrix, which is required to be
positive definite (i.e., all of its eigenvalues are positive). If we construct $\Omega$ as the normalized eigenvectors
matrix of $\Delta$ then multiplying both sides of Eq.~\eqref{eq21} from left by $\Omega^T$ and from right by $\Omega$,
it becomes
\begin{equation}\label{eq22}
\mathrm{Tr}\big(\hat T_n\hat D_l\big)=c_n\delta_{n,l},
\end{equation}
where $\{c_n\}$ are the real positive eigenvalues of $\Delta$ that satisfy $\lim_{n\to\infty}c_n=0$,
$\hat T_n=\sum_m\Omega_{m,n}T_m$ and $\hat D_l=\sum_m\Omega_{m,l}D_m$. Equation~\eqref{eq22} represents a
Hilbert--Schmidt (or Frobenius) inner product in the space of real symmetric square matrices. The resolvent of the
space, which is the Gram matrix, could be evaluated using the known matrices $\{D_n\}_{n=0}^{\infty}$ as follows
\begin{equation}\label{eq23}
G_{n,m}=\frac{1}{\sqrt{c_nc_m}}\mathrm{Tr}\big(\hat D_n\hat D_m\big).
\end{equation}
One can show that $G$ is positive definite and invertible.
%Assuming that $G$ is invertible\corr{ (it always is: $d_{0,k;l}=0$ for $l>k$ and $d_{0,k;k}\neq0$, so the $D_l$ are
%linearly independent and $G$ is positive definite)}, then 
Therefore, $\hat T_n$ will be the dual basis element that can formally be
expressed as
\begin{equation}\label{eq24}
\hat T_n=\sqrt{c_n}\sum_{m=0}^{\infty}\left(G^{-1}\right)_{n,m}\frac{\hat D_m}{\sqrt{c_m}}.
\end{equation}
In Appendix~\ref{APPG}, we show that by a proper choice of the arbitrary matrix $\tilde J$ (equivalently, $\Delta$),
together with a weighted Hilbert--Schmidt inner product that generalizes Eqs.~\eqref{eq23}--\eqref{eq24},
the asymptotic and stability requirements on $\Gamma_{n;m,k}(z)$ (equivalently, $T_n$) are satisfied.

As noted above, an elementary particle in SAQFT is determined once its associated spectral polynomial is given. In our
model, we assume a specific scattering channel. That is, we specify the colliding baryons and the scattered meson.
Hence, the scenario of the model goes as follows: Based on our choice of a scattering channel, the experimentalists
calculate the threshold energy for a test experiment and decide on the beam energy $E$. After the experiment is done,
the data will be searched for the events that test the theory. That is, we search for the proposed meson of an energy
$2E$. For our theory, this means that we need to specify the arbitrary matrix $\tilde J$ and the vertex function
$\Gamma_{n;m,k}(z)$ because knowing those will enable us to solve the fundamental algebraic equation of the theory
which is Eq.~\eqref{eq12} or equivalently Eq.~\eqref{eq19}. Now, to determine the matrix $\tilde J$, we only need to
specify $c_n$ in Eq.~\eqref{eq22}. On the other hand, to determine $\Gamma_{n;m,k}(z)$, we need to solve
{Eq.~\eqref{G6}} for $T_n$. It is easy to see that the second task (solving for $T_n$) is doable once the first
task (specifying $c_n$) is done. However, we should make sure that the values obtained for $\Gamma_{n;m,k}(z)$ are
numerically stable against variation in $N$, the number of spectral modes  ($n,m,k=0,1,\dots,N$). 
%	Stability
%against the quadrature order $\mathcal N$ of Appendix~\ref{APPF} is automatic: for $\mathcal N\ge\frac12(n+m+k+1)$ the
%coefficients $d_{m,k;n}$ are exact, so they do not change when $\mathcal N$ is increased further.}

To validate the theory, another experiment at a different energy must be performed. This gives the vertex function of
the theory at a different energy and enables us to determine 
an energy-independent coupling tensor $g$ if we choose to write
%the coupling tensor of the theory $\eta$ if we choose, for example, 
$\Gamma_{n;m,k}(z)=\gamma(z) g_{n;m,k}$. Repeating more experiments gives a good fit for the vertex function
$\gamma(z)$. Therefore, the steps to validate our theory in this hypothetical, but physically relevant, model are as follows:
\begin{enumerate}
\item Choose the polynomial $q_n(z)$ that represents the colliding baryons by giving $\{\alpha_n,\beta_n\}$.
\item Choose the polynomial $p_n(y)$ that represents the scattered meson by giving $\{\alpha'_n,\beta'_n\}$.
\item Choose the masses of the baryons and meson in units of $\lambda$.
\item Choose $\{c_n\}$ as a function of the parameters of $q_n(z)$ and $p_n(y)$ such that $c_n>0$ and $\lim_{n\to\infty}c_n=0$.
\item Choose large enough $\mathcal N$ and calculate $\{d_{m,k;n}\}$ using either Theorem~2 of Ref.~\cite{31} or Gauss quadrature.
\item Calculate $\Gamma_{n;m,k}(z)$ using {Eq.~\eqref{G6}, with the weights of Eq.~\eqref{G8},} and make sure that these values
are stable against variations in {$N$}.
\end{enumerate}
Since our choice of spectral polynomial is the continuous dual Hahn polynomial of Appendix~\ref{APPE}, then we need to
assign precise values to the polynomial parameters $\{\mu,\sigma,\tau\}$ for the colliding baryons and
$\{\mu',\sigma',\tau'\}$ for the created meson such that $-2>\mu>-3$ and $-1>\mu'>-2$ making $N=2$ (three mass points)
and $N'=1$ (two mass points). In Appendix~\ref{APPE}, the mass points associated with the continuous dual Hahn spectral
polynomial are $z_j=-(j+\mu)^2$ where $j=0,1,2,\dots,N$. Physically, these mass points correspond to the particle internal
(structure) energy levels, $E_j^2=(\text{rest mass})^2+\lambda^2z_j$, with the bounds
$+(\text{rest mass})>E_j>-(\text{rest mass})$. Therefore, consistency requires that
$\mathcal M\ge\lambda\big(\sqrt{|z_j|}\big)_{\max}=-\mu\lambda$ and $M\ge-\mu'\lambda$. Table~\ref{tab1} lists all the
model parameters needed to perform the calculation with $\kappa$ being a running dimensionless parameter.

%\begin{table}[h]
%\centering
%\caption{The model parameters.}\label{tab1}
%\begin{tabular}{lll}
%\toprule
%Property & Parameters & Values\\
%\midrule
%Matrix orthogonality parameter & $c_n(z)$ & {$\displaystyle\kappa(z)\,\frac{\Gamma(\mu'+\sigma')}{\Gamma(n+\mu'+\sigma')}\sqrt{\frac{\Gamma(2\sigma')}{\Gamma(n+1)\Gamma(n+2\sigma')}}$}\\[4mm]
%{Inner-product weights} & {$\omega_i$} & {$\displaystyle\frac{\Gamma(\mu+\sigma)}{\Gamma(i+\mu+\sigma)}\sqrt{\frac{\Gamma(2\sigma)}{\Gamma(i+1)\Gamma(i+2\sigma)}}$}\\[4mm]
%Particles' masses & $\{\mathcal M,M\}$ & $\{3\lambda,2\lambda\}$\\
%%\corr{Mass parameter} & \corr{$m_0$, Eq.~\eqref{eq13}} & \corr{$-8$}\\
%Colliding baryons & $\{\mu,\sigma,\tau\}$ & $\left\{-\tfrac52,3,3\right\}$\\
%Collected mesons & $\{\mu',\sigma',\tau'\}$ & $\left\{-\tfrac32,2,2\right\}$\\
%\bottomrule
%\end{tabular}
%\end{table}

\begin{table}[htbp]
	\centering
	\caption{The model parameters.}\label{tab1}
	\label{tab:model_parameters}
	\renewcommand{\arraystretch}{1.6}
	\begin{tabular}{|l|c|c|}
		\hline
		\textbf{Property} & \textbf{Parameters} & \textbf{Values} \\
		\hline
		Matrix orthogonality parameter
		& $c_n(z)$
		& $\displaystyle \frac{\kappa(z)}
		{\sqrt{n!(\mu+\sigma)_n(\mu+\tau)_n(\sigma+\tau)_n}}$
		\\
		\hline
		Inner product weights
		& $\omega_k$
		& $\displaystyle \frac{1}
		{\sqrt{k!(\mu'+\sigma')_k(\mu'+\tau')_k(\sigma'+\tau')_k}}$
		\\
		\hline
		Particles' masses
		& $\{\mathcal{M},M\}$
		& $\{3\lambda,2\lambda\}$
		\\
		\hline
		Colliding baryons
		& $\{\mu,\sigma,\tau\}$
		& $\displaystyle \left\{-\frac{5}{2},3,3\right\}$
		\\
		\hline
		Collected mesons
		& $\{\mu',\sigma',\tau'\}$
		& $\displaystyle \left\{-\frac{3}{2},2,2\right\}$
		\\
		\hline
	\end{tabular}
\end{table}

We choose $\Delta$ diagonal, $\Delta=\mathrm{diag}(c_n)$, so that $\Omega=\mathbb I$, $\hat T_n=T_n$ and $\hat D_l=D_l$.
The arbitrary matrix of Eq.~\eqref{eq12} is then $\tilde J=J'-\mathrm{diag}(c_n)$, i.e., $\tilde\beta_n=\beta'_n$ and
$\tilde\alpha_n=\alpha'_n-c_n$. The value of $c_n$ in Table~\ref{tab1} equals $\kappa/\prod_{m<n}\beta'_m$.
%, the leading
%coefficient of $p_n(y)$ times $\kappa$. 
It is positive, and it tends to zero faster than any power (roughly like
$(n!)^{-2}$). The weights $\omega_i=1/\prod_{m<i}\beta_m$ are the analogous quantities for the baryon polynomial. 
%The
%overall factor $\kappa(z)$ is not fixed by the two requirements, because $T_n\propto\kappa$. It plays the role of
%$\gamma(z)$ and is to be determined by experiment.
With these choices, the vertex function obtained from Eq.~\eqref{G6} satisfies 
the asymptotic and stability requirements noted above (see also Appendix~\ref{APPG}).
For the parameters of Table~\ref{tab1} with $\kappa=1$, the relation $\mathrm{Tr}(T_nD_l)=c_n\delta_{n,l}$ holds to a relative
accuracy of $10^{-154}$ (160-digit arithmetic). 

%The diagonal elements $(T_n)_{m,m}$ for $n=0,1,2$ decrease
%super-exponentially with $m$, by about 76 orders of magnitude between $m=0$ and $m=20$ (Fig.~\ref{FigG1}). The leading
%blocks of $T_0,\dots,T_3$ are independent of $N$ to all digits of double precision from $N=14$ on [Fig.~\ref{FigG2}(b)].
%For example, $(T_0)_{0,0}=0.9882130584$ for every $N$ between $9$ and $20$. In contrast, the unweighted Eq.~\eqref{eq24}
%gives values of $(T_0)_{0,0}$ that wander between $0.76$ and $0.90$ over the same range of $N$.
%{\bb Explicit $10\times10$ blocks of $T_0$, $T_1$, $T_2$ and $T_{N-1}$ are listed in Table~\ref{TabG1}, and the full
%structure of $T_0$, $T_1$, $T_2$ and $T_{10}$ is shown in Figs.~\ref{FigG3} and~\ref{FigG4}, with their interpretation in
%Appendix~\ref{APPG}, item~5.}
%}

\begin{figure}[h]
	\centering
	\footnotesize
	\begin{minipage}[t]{0.485\linewidth}\centering
		\resizebox{\linewidth}{!}{$T_{0}=\left(\begin{array}{rrrrr}
				9.83\!\times\!10^{-1} & -5.15\!\times\!10^{-2} & -2.90\!\times\!10^{-2} & 4.93\!\times\!10^{-3} & -3.71\!\times\!10^{-4}\\
				-5.15\!\times\!10^{-2} & 1.62\!\times\!10^{-2} & -8.81\!\times\!10^{-4} & -2.74\!\times\!10^{-4} & 3.71\!\times\!10^{-5}\\
				-2.90\!\times\!10^{-2} & -8.81\!\times\!10^{-4} & 3.21\!\times\!10^{-4} & -1.19\!\times\!10^{-5} & -7.88\!\times\!10^{-7}\\
				4.93\!\times\!10^{-3} & -2.74\!\times\!10^{-4} & -1.19\!\times\!10^{-5} & 1.52\!\times\!10^{-6} & -4.14\!\times\!10^{-8}\\
				-3.71\!\times\!10^{-4} & 3.71\!\times\!10^{-5} & -7.88\!\times\!10^{-7} & -4.14\!\times\!10^{-8} & 2.76\!\times\!10^{-9}
			\end{array}\right)$}
	\end{minipage}%
	\hfill
	\begin{minipage}[t]{0.485\linewidth}\centering
		\resizebox{\linewidth}{!}{$T_{1}=\left(\begin{array}{rrrrr}
				7.82 & 9.30\!\times\!10^{-1} & -6.24\!\times\!10^{-1} & 8.74\!\times\!10^{-2} & -6.26\!\times\!10^{-3}\\
				9.30\!\times\!10^{-1} & 3.35\!\times\!10^{-1} & -1.67\!\times\!10^{-2} & -5.99\!\times\!10^{-3} & 7.40\!\times\!10^{-4}\\
				-6.24\!\times\!10^{-1} & -1.67\!\times\!10^{-2} & 6.80\!\times\!10^{-3} & -2.38\!\times\!10^{-4} & -1.78\!\times\!10^{-5}\\
				8.74\!\times\!10^{-2} & -5.99\!\times\!10^{-3} & -2.38\!\times\!10^{-4} & 3.24\!\times\!10^{-5} & -8.52\!\times\!10^{-7}\\
				-6.26\!\times\!10^{-3} & 7.40\!\times\!10^{-4} & -1.78\!\times\!10^{-5} & -8.52\!\times\!10^{-7} & 5.90\!\times\!10^{-8}
			\end{array}\right)$}
	\end{minipage}\\[3mm]
	\begin{minipage}[t]{0.485\linewidth}\centering
		\resizebox{\linewidth}{!}{$T_{2}=\left(\begin{array}{rrrrr}
				1.08 & 6.86\!\times\!10^{-1} & -2.17\!\times\!10^{-1} & 2.71\!\times\!10^{-2} & -1.88\!\times\!10^{-3}\\
				6.86\!\times\!10^{-1} & 8.45\!\times\!10^{-1} & -1.07\!\times\!10^{-2} & -7.22\!\times\!10^{-3} & 6.23\!\times\!10^{-4}\\
				-2.17\!\times\!10^{-1} & -1.07\!\times\!10^{-2} & 7.49\!\times\!10^{-3} & -2.01\!\times\!10^{-4} & -2.38\!\times\!10^{-5}\\
				2.71\!\times\!10^{-2} & -7.22\!\times\!10^{-3} & -2.01\!\times\!10^{-4} & 3.63\!\times\!10^{-5} & -8.35\!\times\!10^{-7}\\
				-1.88\!\times\!10^{-3} & 6.23\!\times\!10^{-4} & -2.38\!\times\!10^{-5} & -8.35\!\times\!10^{-7} & 6.70\!\times\!10^{-8}
			\end{array}\right)$}
	\end{minipage}%
	\hfill
	\begin{minipage}[t]{0.485\linewidth}\centering
		\resizebox{\linewidth}{!}{$T_{3}=\left(\begin{array}{rrrrr}
				-1.01\!\times\!10^{-1} & -1.40\!\times\!10^{-3} & 1.49\!\times\!10^{-2} & -1.73\!\times\!10^{-3} & 9.74\!\times\!10^{-5}\\
				-1.40\!\times\!10^{-3} & 2.13\!\times\!10^{-1} & 5.78\!\times\!10^{-2} & -5.96\!\times\!10^{-3} & 2.46\!\times\!10^{-4}\\
				1.49\!\times\!10^{-2} & 5.78\!\times\!10^{-2} & 5.74\!\times\!10^{-3} & -8.63\!\times\!10^{-5} & -2.21\!\times\!10^{-5}\\
				-1.73\!\times\!10^{-3} & -5.96\!\times\!10^{-3} & -8.63\!\times\!10^{-5} & 2.87\!\times\!10^{-5} & -5.22\!\times\!10^{-7}\\
				9.74\!\times\!10^{-5} & 2.46\!\times\!10^{-4} & -2.21\!\times\!10^{-5} & -5.22\!\times\!10^{-7} & 5.37\!\times\!10^{-8}
			\end{array}\right)$}
	\end{minipage}\\[3mm]
	\begin{minipage}[t]{0.485\linewidth}\centering
		\resizebox{\linewidth}{!}{$T_{4}=\left(\begin{array}{rrrrr}
				2.73\!\times\!10^{-3} & -8.72\!\times\!10^{-4} & 3.87\!\times\!10^{-4} & 3.37\!\times\!10^{-5} & -2.66\!\times\!10^{-6}\\
				-8.72\!\times\!10^{-4} & 5.44\!\times\!10^{-3} & 9.04\!\times\!10^{-3} & 5.09\!\times\!10^{-4} & -6.29\!\times\!10^{-5}\\
				3.87\!\times\!10^{-4} & 9.04\!\times\!10^{-3} & 6.78\!\times\!10^{-3} & 7.60\!\times\!10^{-6} & -1.36\!\times\!10^{-5}\\
				3.37\!\times\!10^{-5} & 5.09\!\times\!10^{-4} & 7.60\!\times\!10^{-6} & 1.59\!\times\!10^{-5} & -1.77\!\times\!10^{-7}\\
				-2.66\!\times\!10^{-6} & -6.29\!\times\!10^{-5} & -1.36\!\times\!10^{-5} & -1.77\!\times\!10^{-7} & 3.00\!\times\!10^{-8}
			\end{array}\right)$}
	\end{minipage}%
	\hfill
	\begin{minipage}[t]{0.485\linewidth}\centering
		\resizebox{\linewidth}{!}{$T_{10}=\left(\begin{array}{rrrrr}
				-3.83\!\times\!10^{-14} & -1.22\!\times\!10^{-14} & 4.60\!\times\!10^{-15} & -5.79\!\times\!10^{-16} & 3.25\!\times\!10^{-17}\\
				-1.22\!\times\!10^{-14} & -1.81\!\times\!10^{-14} & 1.99\!\times\!10^{-15} & -2.33\!\times\!10^{-15} & 2.34\!\times\!10^{-16}\\
				4.60\!\times\!10^{-15} & 1.99\!\times\!10^{-15} & -1.15\!\times\!10^{-14} & 1.08\!\times\!10^{-15} & -7.29\!\times\!10^{-15}\\
				-5.79\!\times\!10^{-16} & -2.33\!\times\!10^{-15} & 1.08\!\times\!10^{-15} & -2.18\!\times\!10^{-14} & -5.40\!\times\!10^{-14}\\
				3.25\!\times\!10^{-17} & 2.34\!\times\!10^{-16} & -7.29\!\times\!10^{-15} & -5.40\!\times\!10^{-14} & 6.55\!\times\!10^{-13}
			\end{array}\right)$}
	\end{minipage}
	\caption{Sample of the vertex functions $\Gamma_{n;m,k}(z)$ at the energy $E$, shown as the top-left
		$5\times5$ blocks of the matrices $T_n$, Eq.~\eqref{eq20a}, for $n=0,1$ (top row), $n=2,3$ (middle row) and $n=4,10$ (bottom row).
		Rows are indexed by $m$ and columns by $k$, with the baryon spectral modes $m,k=0,1,2,3,4$. The physical
		parameters are those given in Table~\ref{tab1} with $\kappa=1$; the matrices were computed with Eq.~\eqref{G6}
		at truncation $N=36$, and all displayed digits are unchanged for $N=30$.}\label{FigT}
\end{figure}

Figure~\ref{FigT} shows a sample of matrices $\{T_n\}$ representing the vertex functions $\Gamma_{n;m,k}(z)$
at the energy $E$, which were calculated as outlined in Appendix~\ref{APPG} using the parameters given in
Table~\ref{tab1}. It is evident that for a given index (meson spectral mode) $n$, the coupling to the baryon
spectral modes $m$ or $k$ diminishes very rapidly; much more rapidly than what we have experienced in our earlier
study in Ref.~\cite{26} where the interaction was among structureless scalars and spinors (two leptons and a
massless scalar). {For $n\ge3$ the largest elements move away from $(m,k)=(0,0)$ towards $m+k\approx n$, as
	seen in $T_3$, $T_4$ and $T_{10}$, but away from that region the elements again decay rapidly, and the overall size of
	$T_n$ is set by $c_n$ (e.g., $c_{10}=7.86\!\times\!10^{-15}$).} Physically, this is compatible with the observation that the
strong interaction among hadrons is short range whereas that for leptons (like that in QED) is long range.
Technically, the spectral polynomial used in Ref.~\cite{26} was the Laguerre polynomial which has a purely
continuous spectrum and recursion coefficients that behave asymptotically as
$\lim_{n\to\infty}\{\alpha_n,\beta_n\}\sim n$. In Ref.~\cite{26} though, the calculation was done perturbatively
and the bare coupling tensor $\eta$ for a given spectral mode of the scalar, $n$, goes like
$\lim_{m,k\to\infty}\eta_{n;m,k}\sim C_n\,m^{-1}k^{-1}$, where $C_n$ is some constant independent of $m$ and $k$.
Here, on the other hand, the spectral polynomial is the continuous dual Hahn polynomial, which has a mixed spectrum
and its recursion coefficients have the asymptotic behavior $\lim_{n\to\infty}\{\alpha_n,\beta_n\}\sim n^2$.

\section{Conclusion}\label{CC}

In the conventional theory, a quantum field that represents an elementary
particle is constructed as a linear combination of continuous excitations
of plane waves. Each excitation is written as
$e^{-iEt}e^{i\vec{k}\vec{r}}$ which has a constant amplitude
and infinite oscillations that extends over the whole space. On the other
hand, in SAQFT the quantum field consists of an infinite linear sum of
discrete spectral modes. The $n$th spectral mode is written as
$e^{-iEt}\phi_n(\vec{r})$ that extends over the whole space but with
a decaying amplitude and, typically, $n$ oscillations. Moreover, in
conventional QFT, one may choose to work with the quantum fields in
space-time $(t,\vec{r})$ or alternatively in its conjugate space --
the energy-momentum $(E,\vec{k})$. Similarly, in SAQFT, one may
choose to work with the spectral modes $e^{-iEt}\phi_n(\vec{r})$ in
space-time or in its conjugate space that consists of the spectral
polynomials $\{\sqrt{\rho(z)}\,p_n(z)\}$. These polynomials carry a
faithful representation of the elementary particle. If the polynomials
have a pure continuous weight function $\rho(z)$ then the associated
particle is structureless (e.g., leptons and massless particles). On the
other hand, if it consists of a continuous and discrete components then
the elementary particle has an internal structure like hadrons. The size
of the structure equals the number of mass points in the discrete
spectrum.

In this article, we considered hadrons within SAQFT formulation and
showed that we can describe them and their interaction without the need
for postulating constituent particles (like quarks) to account for their
internal structure. To demonstrate structure-changing interaction among
hadrons, we considered an example of baryon-antibaryon annihilation
into a scalar meson. We utilized a nonperturbative procedure using a
conventional Yukawa-type interaction. The model produced short-range
strong couplings of spectral modes that bear clear resemblance to the
known strong interaction among hadrons. However, the result is not
unique and experimental input is needed to fix some of the parameters
in the theory. Nonetheless, we were able to accomplish that without
reference to quarks, gluons, color charges, or use of QCD tools.

Several questions remain open. The overall strength $\kappa(z)$, equivalently $\gamma(z)$, and the selection among the
admissible solutions must be fixed by physical input, ultimately by experiment, as outlined in Sec.~\ref{NR}. The
parameters of Table~\ref{tab1} are illustrative and are not fitted to hadron data. The next steps are to confront the
scheme with measured hadronic channels, to determine $\kappa(z)$ from data at several beam energies, and to identify the
selection rules that govern changes of hadron structure. Since SAQFT is free of divergences, these questions can be
addressed without renormalization.

%Several questions remain open. The running coupling strength
%$\kappa(z)$ and the selection among admissible solutions must be fixed
%by physical input, ultimately by experiment, as outlined in Sec.~III.
%The parameters of Table~I are illustrative and are not fitted to hadron
%data. The next steps are to confront the scheme with measured hadronic
%channels at several beam energies, and to identify the selection rules
%that govern changes in hadron structure. Since SAQFT is free of
%divergences, these questions can be addressed without renormalization.

\subsection*{ACKNOWLEDGEMENT}
We are grateful to Dr. I. Assi (Memorial University of Newfoundland, St. John's, NL, Canada) for his input that led to the result in Eq. \eqref{eq23}. % CHECK: Eq. (23) is only the definition of T_n; the dual-basis result is Eq. (26).

\appendix

\section{Scalars in SAQFT -- Structureless particles\footnote{For ease of reference and for the benefit of the reader, this Appendix is a partial reproduction of Section~2 of our open-access article~\cite{26}.}}\label{APPA}

In SAQFT and adopting the relativistic units $\hbar=c=1$ the positive-energy component of the
quantum field associated with a structureless scalar particle in $3+1$ Minkowski space-time is
represented by the following Fourier expansion in the energy
\begin{equation}\label{A1}
\Phi(t,\vec{r})=\int dE\,\sqrt{2E}\,e^{-iEt}\sum_{n=0}^{\infty}a_n(E)\phi_n(\vec{r}),
\tag{A1}
\end{equation}
where $E^2\ge M^2$ with $M$ being the rest mass of the particle. On the physical subspace,
\begin{equation}\label{A2}
a_n(E)\big|\mathrm{phys}\big\rangle=p_n(z)\left[a_0(E)\big|\mathrm{phys}\big\rangle\right],
\tag{A2}
\end{equation}
making $p_0=1$ with $z$ being a real dimensionless energy-dependent parameter called the
spectral parameter. $\{p_n(z)\}_{n=0}^{\infty}$ is a complete set of real functions of $z$
whereas $a_0(E)$ is an operator-valued object (the annihilation operator) that satisfies the
following commutation algebra
\begin{equation}\label{A3}
\left[a_0(E), a_0^\dagger(E')\right]=
a_0(E) a_0^\dagger(E') - a_0^\dagger(E') a_0(E)=
f(E)\delta(E-E'),
\tag{A3}
\end{equation}
and $f(E)$ is a positive definite function to be determined below by canonical quantization.

$\{\phi_n(\vec{r})\}_{n=0}^{\infty}$ is a complete set of spatial functions that form an
invariant subspace in the domain of the 3D Laplacian operator. That is,
$\vec{\nabla}^2\phi_n\in\{\phi_m\}_{m=0}^{\infty}$. Specifically, they are required to satisfy
the following differential relation
\begin{equation}\label{A4}
-\vec{\nabla}^2\phi_n(\vec{r})=\lambda^2\left[\alpha_n\phi_n(\vec{r})
+\beta_{n-1}\phi_{n-1}(\vec{r})+\beta_n\phi_{n+1}(\vec{r})\right],
\tag{A4}
\end{equation}
where $\lambda$ is a real universal constant of inverse length dimension\footnote{The physical
interpretation of this universal parameter is to be determined. It could be that $\lambda^4$
is the energy density of the vacuum of SAQFT, or that $\lambda^2$ is proportional to the
cosmological constant of space-time, or that $\lambda$ is the mass of the Higgs particle, etc.}.
The coefficients $\{\alpha_n,\beta_n\}_{n=0}^{\infty}$ are real dimensionless parameters such
that $\beta_n\neq0$ for all $n$ and by definition $\beta_{-1}:=0$. Using (\ref{A4})  in the free
Klein-Gordon wave equation, $\left(\partial_t^2-\vec{\nabla}^2+M^2\right)\Phi(t,\vec{r})=0$,
results in the following algebraic relation
\begin{equation}\label{A5}
z\,p_n(z)=\alpha_np_n(z)+\beta_{n-1}p_{n-1}(z)+\beta_np_{n+1}(z),
\tag{A5}
\end{equation}
for $n=1,2,3,\ldots$ and with $z=(E^2-M^2)/\lambda^2=\vec{k}^2/\lambda^2$. This equation is a
symmetric three-term recursion relation that makes $\{p_n(z)\}$ a sequence of polynomials in
$z$ (called the spectral polynomials) with the two initial values $p_0(z)=1$ and $p_1(z)$ a
two-parameter linear function of $z$. Now, (\ref{A5}) has two linearly independent polynomial
solutions. We choose the solution with the initial values $p_0(z)=1$ and
$p_1(z)=(z-\alpha_0)/\beta_0$. The spectral theorem (a.k.a.\ Favard theorem)~\cite{27,28,29,30}
states that the polynomial solutions of the recursion (\ref{A5}), with the recursion coefficients
$\{\beta_n^2\}$ being positive definite, satisfy the following orthogonality relation
\begin{equation}\label{A6}
\int_0^\infty\rho(z)p_n(z)p_m(z)dz=\delta_{n,m},
\tag{A6}
\end{equation}
with $\rho(z)$ being the associated weight function, which is positive definite and will be
related to $f(E)$ of Eq.~(\ref{A3})  by canonical quantization. All elements of the theory including
$p_n(z)$, $\phi_n(\vec{r})$, $\alpha_n$, $\beta_n$, $a_0(E)$, $\rho(z)$ transform in a special
manner under the action of the Poincar\'e transformation (space-time translation and rotation)
such that relativistic invariance and covariance of the theory is maintained. It is evident
that the quantum field (\ref{A1})  is constructed as an infinite sum of discrete spectral modes. The
$n$th spectral mode is a space-time wave function $e^{-iEt}\phi_n(\vec{r})$ with energy
normalization factor $\sqrt{\rho(z)}p_n(z)$. Typically, it is oscillatory over the whole
configuration space with $n$ nodes and asymptotically decaying amplitude. The quantum fields in
this theory are created, annihilated, propagated and coupled on the level of individual
spectral modes of the field rather than in totality as in conventional QFT.

The fundamental algebraic relation (\ref{A5}) , which is equivalent to the free Klein-Gordon wave
equation, is the reason behind the spectral and algebraic structure of the theory. In fact,
postulating the three-term recursion relation (\ref{A5})  eliminates the need for specifying a free
field wave equation. Furthermore, once the set of spectral polynomials $\{p_n(z)\}$ is given
then all physical properties of the corresponding particle are determined. Therefore, the
spectral polynomials carry a physically faithful representation of the quantum field and
constitute the only essential ingredient in the theory. All physical processes, including
transition amplitudes, are fully determined once changes to these polynomials are identified.

Now, the conjugate quantum field $\overline{\Phi}(t,\vec{r})$ is obtained from \eqref{A1} by complex
conjugation and the replacement $\phi_n(\vec{r})\mapsto\overline{\phi}_n(\vec{r})$ where the
pair $\{\phi_n(\vec{r}),\overline{\phi}_n(\vec{r})\}$ satisfies the following orthogonality
and completeness properties
\begin{align}\label{A7a}
\big\langle\phi_n(\vec{r})\big|\overline{\phi}_{n'}(\vec{r})\big\rangle&=
\big\langle\overline{\phi}_n(\vec{r})\big|\phi_{n'}(\vec{r})\big\rangle=\delta_{n,n'},\tag{A7a}\\
\sum_{n=0}^{\infty}\phi_n(\vec{r})\overline{\phi}_n(\vec{r}')&=
\sum_{n=0}^{\infty}\overline{\phi}_n(\vec{r})\phi_n(\vec{r}')=\delta^3(\vec{r}-\vec{r}').\tag{A7b} \label{A7b}
\end{align}
Therefore, we write $\overline{\Phi}(t,\vec{r})$ as
\begin{equation}\label{A8}
\overline{\Phi}(t,\vec{r})=\int dE\,\sqrt{2E}\,e^{iEt}\sum_{n=0}^{\infty}a_n^\dagger(E)\overline{\phi}_n(\vec{r}).
\tag{A8}
\end{equation}
Using the commutators of the creation/annihilation operators shown above as \eqref{A3} and
noting that $2E\,dE=\lambda^2 dz$, we can write
\begin{equation}\label{A9}
\big[\Phi(t,\vec{r}),\overline{\Phi}(t',\vec{r}')\big]
=\sum_{n,m}\phi_n(\vec{r})\overline{\phi}_m(\vec{r}')
\left[\int_0^\infty e^{-iE(t-t')}\lambda^2 f(E)p_n(z)p_m(z)dz\right].
\tag{A9}
\end{equation}
The orthogonality \eqref{A6} and the completeness (\ref{A7b}) turn this equation with $t=t'$ into
\begin{equation}\label{A10}
\big[\Phi(t,\vec{r}),\overline{\Phi}(t,\vec{r}')\big]=\delta^3(\vec{r}-\vec{r}'),
\tag{A10}
\end{equation}
provided that we take $\lambda^2 f(E)=\rho(z)$, which makes the commutator (A3) read as
follows
\begin{equation}\label{A11}
\big[a_0(E),a_0^\dagger(E')\big]=\lambda^{-2}\rho(z)\delta(E-E').
\tag{A11}
\end{equation}
Moreover, it is straightforward to write
\begin{equation}\label{A12}
\big[\Phi(t,\vec{r}),\Phi(t,\vec{r}')\big]=\big[\overline{\Phi}(t,\vec{r}),\overline{\Phi}(t,\vec{r}')\big]=0.
\tag{A12}
\end{equation}
In the canonical quantization of fields~\cite{33,34,35}, equations (\ref{A10}) and (\ref{A12}) give the
canonical conjugate to $\Phi(t,\vec{r})$ as $\Pi(t,\vec{r})=i\,\overline{\Phi}(t,\vec{r})$.
Furthermore, in analogy with conventional QFT~\cite{33,34,35}, we can write (\ref{A9}) as
\begin{equation}\label{A13}
\big[\Phi(t,\vec{r}),\overline{\Phi}(t',\vec{r}')\big]=i\Delta(t-t',\vec{r}-\vec{r}'),
\tag{A13}
\end{equation}
giving the singular two-point function $\Delta(t-t',\vec{r}-\vec{r}')$ as follows
\begin{equation}\label{A14}
i\Delta(t-t',\vec{r}-\vec{r}')=\sum_{n,m}\phi_n(\vec{r})\overline{\phi}_m(\vec{r}')
\left[\int_0^\infty e^{-iE(t-t')}\rho(z)p_n(z)p_m(z)dz\right].
\tag{A14}
\end{equation}
Additionally, (\ref{A10}) and (\ref{A13}) give $i\Delta(0,\vec{r}-\vec{r}')=\delta^3(\vec{r}-\vec{r}')$.

A real (neutral) scalar particle in $3+1$ space-time is represented by the quantum field
$\frac{1}{\sqrt2}\left[\Phi(t,\vec{r})+\lambda^{-1}\overline{\Phi}(t,\vec{r})\right]$ with
$\overline{\phi}_n(\vec{r})\propto\lambda\phi_n^*(\vec{r})$. On the other hand, a complex
(charged) scalar particle is represented by a quantum field whose positive-energy component is
$\frac{1}{\sqrt2}\left[\Phi_+(t,\vec{r})+\Phi_-^\dagger(t,\vec{r})\right]$ and its
negative-energy component is $\frac{1}{\sqrt2}\left[\overline{\Phi}_+(t,\vec{r})+\overline{\Phi}_-^\dagger(t,\vec{r})\right]$
where $\Phi_\pm(t,\vec{r})$ correspond to the two independent solutions of the Klein-Gordon
equation. They are identical to (\ref{A1}) but with associated spectral polynomials
$\{p_n^\pm(z)\}$ along with their recursion coefficients $\{\alpha_n^\pm,\beta_n^\pm\}$ and
weight functions $\rho^\pm(z)$, spatial functions
$\{\phi_n^\pm(\vec{r}),\overline{\phi}_n^\pm(\vec{r})\}$, and the annihilation operators
$a_0^\pm(E)$ that satisfy
\begin{align}
\big[a_0^s(E),a_0^{s'\dagger}(E')\big]=\delta_{s,s'}\lambda^{-2}\rho^s(z)\delta(E-E'),
\tag{A15}
\end{align}
where $s$ and $s'$ stand for $\pm$.

\section{Scalars in SAQFT -- Particles with structure}\label{APPB}

Spectral polynomials that are physically relevant to SAQFT must satisfy the three-term
recursion relation (\ref{A5}). However, not all of them satisfy the orthogonality (\ref{A6}). Some satisfy
a generalized version of this orthogonality where the continuous spectrum is augmented by a
discrete component. In that case, the orthogonality reads as follows
\begin{equation}\label{B1}
\int_0^\infty\rho(z)p_n(z)p_m(z)dz+\sum_{j=0}^{N}\varsigma_j p_n(z_j)p_m(z_j)=\delta_{n,m},
\tag{B1}
\end{equation}
where $\varsigma_j$ is the discrete component of the weight function, which is positive
definite, and the ``mass points''
$z_j=(E_j^2-M^2)/\lambda^2$ with $0\le E_j^2<M^2$. The non-negative integer $N$ is equal to
the size of the particle structure minus one. In this case, the positive-energy component of
the quantum field that represents the scalar particle with structure and its conjugate read as
follows
\begin{align}\label{B2a}
\Phi(t,\vec{r})&=\int dE\,\sqrt{2E}\,e^{-iEt}\left(\sum_{n=0}^{\infty}a_n(E)\phi_n(\vec{r})\right)
+\sum_{j=0}^{N}e^{-iE_jt}\left(\sum_{n=0}^{\infty}a_n^j\phi_n(\vec{r})\right),\tag{B2a}\\
\overline{\Phi}(t,\vec{r})&=\int dE\,\sqrt{2E}\,e^{iEt}\left(\sum_{n=0}^{\infty}a_n^\dagger(E)\overline{\phi}_n(\vec{r})\right)
+\sum_{j=0}^{N}e^{iE_jt}\left(\sum_{n=0}^{\infty}a_n^{j\dagger}\overline{\phi}_n(\vec{r})\right),\tag{B2b}\label{B2b}
\end{align}
where $a_n^j|\mathrm{phys}\rangle=p_n(z_j)\big[a_0^j|\mathrm{phys}\rangle\big]$. The discrete
structure-annihilation operators $\{a_0^j\}_{j=0}^{N}$ satisfy the commutation algebra
\begin{equation}\label{B3}
\big[a_0^i,a_0^{j\dagger}\big]=\varsigma_j\delta^{i,j},
\tag{B3}
\end{equation}
which complements the continuous relation (\ref{A11}). Moreover, the discrete and continuous
creation/annihilation operators commute. Now, despite that $N$ can assume any non-negative
integer value, stability of the particle decreases significantly (i.e., it decays rapidly) as
$N$ becomes large. The singular two-point function $\Delta(t-t',\vec{r}-\vec{r}')$ shown by
(\ref{A14}) for structureless particles becomes
\begin{equation}\label{B4}
i\Delta(t-t',\vec{r}-\vec{r}')=\sum_{n,m}\phi_n(\vec{r})\overline{\phi}_m(\vec{r}')
\left[\int_0^\infty e^{-iE(t-t')}\rho(z)p_n(z)p_m(z)dz
+\sum_{j=0}^{N}e^{-iE_j(t-t')}\varsigma_j p_n(z_j)p_m(z_j)\right].
\tag{B4}
\end{equation}

\section{Spinors in SAQFT -- Structureless particles\footnote{For ease of reference and for the benefit of the reader, this Appendix is a partial reproduction of Appendix \ref{APPB} of our open-access article~\cite{26}.}}\label{APPC}

We provide in this Appendix a brief description of the four-component quantum field
$\Psi(t,\vec{r})$ representing the Dirac spinor with spin up $\uparrow$ and spin down
$\downarrow$ in $3+1$ Minkowski space-time. If we adopt the conventional representation of the
$4\times4$ Dirac gamma matrices,
\[
\gamma^0=\begin{pmatrix}{\mathbb I}&0\\0&-{\mathbb I}\end{pmatrix},\qquad
\vec{\gamma}=\begin{pmatrix}0&\vec{\sigma}\\-\vec{\sigma}&0\end{pmatrix},
\]
where ${\mathbb I}$ is the $2\times2$ unit matrix and $\{\vec\sigma\}$ are the three Pauli spin
matrices, then the free Dirac equation for $\Psi^{\uparrow\downarrow}(t,\vec{r})$ reads
$\sum_{\mu=0}^{3}\bigl(i\gamma^\mu\partial_\mu-\mathcal{M}\bigr)\Psi^{\uparrow\downarrow}(t,\vec{r})=0$,
where $\mathcal M$ is the rest mass of the spinor. Multiplying the equation from left by
$\gamma^0$, we obtain the following $4\times4$ matrix wave equation
\begin{equation}\label{C1}
\begin{pmatrix}
\left(i\partial_t-\mathcal{M}\right){\mathbb I} & i\vec{\sigma}\cdot\vec{\nabla}\\
i\vec{\sigma}\cdot\vec{\nabla} & \left(i\partial_t+\mathcal{M}\right){\mathbb I}
\end{pmatrix}
\binom{\Psi_+^{\uparrow\downarrow}(t,\vec{r})}{\Psi_-^{\uparrow\downarrow}(t,\vec{r})}=0.
\tag{C1}
\end{equation}
The positive-energy two-component quantum fields associated with a structureless Dirac spinor
are written as
\begin{align}\label{C2a}
\Psi_\pm^{\uparrow}(t,\vec{r})&=\int dE\,\sqrt{2E}\,e^{-iEt}\sum_{n=0}^{\infty}b_n^{\uparrow}(E)\chi_n^\pm(\vec{r}),\tag{C2a}\\
\Psi_\pm^{\downarrow}(t,\vec{r})&=\int dE\,\sqrt{2E}\,e^{-iEt}\sum_{n=0}^{\infty}b_n^{\downarrow}(E)\chi_n^\pm(\vec{r}),\tag{C2b}\label{C2b}
\end{align}
where $b_n^{\uparrow\downarrow}(E)=b_0^{\uparrow\downarrow}(E)q_n^{\uparrow\downarrow}(z)$
making $q_0^{\uparrow\downarrow}(z)=1$ and the spectral parameter $z$ is to be determined. The
creation and annihilation operators satisfy the following anti-commutation algebra
\begin{equation}\label{C3}
\left\{b_0^\iota(E),b_0^{\iota'\dagger}(E')\right\}=
%b_0^\iota (E)b{_0^{\iota '}^\dagger}(E') + b{_0^{\iota '}^\dagger }(E')\,b_0^\iota (E)
b_0^\iota(E)b_0^{\iota'\dagger}(E')+b_0^{\iota'\dagger}(E')  b_0^\iota(E)
=\delta_{\iota,\iota'}f^\iota(E)\delta(E-E'),
\tag{C3}
\end{equation}
where $\iota$ and $\iota'$ stand for the $\uparrow\downarrow$ spins and $f^\iota(E)$ is a
positive definite function to be determined below by canonical quantization.
$\{\chi_n^\pm(\vec{r})\}$ are two-component spatial functions that satisfy the following
coupled differential relations
\begin{align}\label{C4a}
-i\vec{\sigma}\cdot\vec{\nabla}\chi_n^-(\vec{r})&=\lambda\left[c_n\chi_n^+(\vec{r})+d_n\chi_{n-1}^+(\vec{r})\right],\tag{C4a}\\
-i\vec{\sigma}\cdot\vec{\nabla}\chi_n^+(\vec{r})&=\lambda\left[c_n\chi_n^-(\vec{r})+d_{n+1}\chi_{n+1}^-(\vec{r})\right],\tag{C4b}\label{C4b}
\end{align}
where $\{c_n,d_n\}$ are dimensionless constants such that $c_nd_{n+1}>0$ for all $n$. The first
(second) relation above is referred to as the forward (backward) shift operator. Using ({\rr C4}),
the coupled free Dirac equation (\ref{C1}) becomes the following set of two algebraic difference
relations
\begin{align}\label{C5a}
\left(E+\mathcal{M}\right)q_n^s(z)&=\lambda\left[c_nq_n^s(z)+d_nq_{n-1}^s(z)\right],&\text{for }E<-\mathcal{M},\tag{C5a}\\
\left(E-\mathcal{M}\right)q_n^s(z)&=\lambda\left[c_nq_n^s(z)+d_{n+1}q_{n+1}^s(z)\right],&\text{for }E>+\mathcal{M}.\tag{C5b}\label{C5b}
\end{align}
Multiplying both sides of (\ref{C5a}) by $E-\mathcal M$ for $E>+\mathcal M$ and using (\ref{C5b}),
we obtain the following algebraic relation
\begin{equation}\label{C6a}
\left(E^2-\mathcal{M}^2\right)q_n^s(z)=\lambda^2\left[\left(c_n^2+d_n^2\right)q_n^s(z)
+\left(c_{n-1}d_n\right)q_{n-1}^s(z)+\left(c_nd_{n+1}\right)q_{n+1}^s(z)\right].
\tag{C6a}
\end{equation}
On the other hand, if we multiply both sides of (\ref{C5b}) by $E+\mathcal M$ for $E<-\mathcal M$
and use (\ref{C5a}), we obtain
\begin{equation}\label{C6b}
\left(E^2-\mathcal{M}^2\right)q_n^s(z)=\lambda^2\left[\left(c_n^2+d_{n+1}^2\right)q_n^s(z)
+\left(c_nd_n\right)q_{n-1}^s(z)+\left(c_{n+1}d_{n+1}\right)q_{n+1}^s(z)\right].
\tag{C6b}
\end{equation}
One of the two ({\rr C6}) relations is associated with spin up and the other with spin down. Both are
identical to the three-term recursion relation (\ref{A5}) where we adopt the following parameter
assignments
\begin{equation}\label{C7}
\alpha_n^\downarrow=c_n^2+d_n^2,\quad\beta_{n-1}^\downarrow=c_{n-1}d_n,
\qquad\text{or}\qquad
\alpha_n^\uparrow=c_n^2+d_{n+1}^2,\quad\beta_n^\uparrow=c_{n+1}d_{n+1},
\tag{C7}
\end{equation}
with $z=(E^2-\mathcal M^2)/\lambda^2$. The recursion coefficients of the spectral polynomials
$q_n^s(z)$ can be transformed into each other by the parameter map $d_n\mapsto c_n$,
$c_n\mapsto d_{n+1}$. Therefore, $\{q_n^s(z)\}$ is a sequence of orthogonal spectral
polynomials in $z$ that satisfy the symmetric three-term recursion relation (\ref{A5}) with
$\{\alpha_n^s,\beta_n^s\}$ shown in (\ref{C7}). The initial values are $q_0^s(z)=1$ and
$q_1^s(z)=(z-\alpha_0^s)/\beta_0^s$. Moreover, $\{q_n^s(z)\}$ satisfy the orthogonality
relation ({\ref{A6}) with weight $\omega^s(z)$. One can also show that the pair of equations ({\rr C4}) give
\begin{align}
-\vec{\nabla}^2\chi_n^+(\vec{r})&=\lambda^2\left[\alpha_n^\uparrow\chi_n^+(\vec{r})
+\beta_{n-1}^\uparrow\chi_{n-1}^+(\vec{r})+\beta_n^\uparrow\chi_{n+1}^+(\vec{r})\right],\tag{C8a}\\
-\vec{\nabla}^2\chi_n^-(\vec{r})&=\lambda^2\left[\alpha_n^\downarrow\chi_n^-(\vec{r})
+\beta_{n-1}^\downarrow\chi_{n-1}^-(\vec{r})+\beta_n^\downarrow\chi_{n+1}^-(\vec{r})\right].\tag{C8b}
\end{align}

The conjugate spinor quantum field $\overline{\Psi}^{\uparrow\downarrow}(t,\vec{r})$ is
obtained from ({\rr C2}) by the maps: $\Psi_\pm^{\uparrow\downarrow}\mapsto\left(\Psi_\pm^{\uparrow\downarrow}\right)^\dagger$
and $\chi_n^\pm\mapsto\overline{\chi}_n^\pm$ where
\begin{align}\label{C9a}
\big\langle\chi_n^r(\vec{r})\big|\overline{\chi}_m^{r'}(\vec{r})\big\rangle&=
\big\langle\overline{\chi}_n^r(\vec{r})\big|\chi_m^{r'}(\vec{r})\big\rangle=\delta_{r,r'}\delta_{n,m},\tag{C9a}\\
\sum_{n=0}^{\infty}\chi_n^r(\vec{r})\overline{\chi}_n^{r'}(\vec{r}')&=
\sum_{n=0}^{\infty}\overline{\chi}_n^r(\vec{r})\chi_n^{r'}(\vec{r}')=\delta_{r,r'}\delta^3(\vec{r}-\vec{r}'),\tag{C9b}\label{C9b}
\end{align}
where $r$ and $r'$ stand for the four spinor components $1,2,3,4$ with
$\chi_n^+=\binom{\chi_n^1}{\chi_n^2}$, $\chi_n^-=\binom{\chi_n^3}{\chi_n^4}$. Moreover, we can
write $\overline{\Psi}^{\uparrow\downarrow}(t,\vec{r})$ as follows
\begin{equation}
\overline{\Psi}^s(t,\vec{r})=\int dE\,\sqrt{2E}\,e^{iEt}\sum_{n=0}^{\infty}b_n^{s\dagger}(E)\overline{\chi}_n^\pm(\vec{r}).
\tag{C10}
\end{equation}
Using the anti-commutators (\ref{C3}), we can write
\begin{equation}\label{C11}
\big\{\Psi_r^s(t,\vec{r}),\overline{\Psi}_{r'}^{s'}(t',\vec{r}')\big\}
=\delta_{s,s'}\sum_{n,m}\chi_n^r(\vec{r})\overline{\chi}_m^{r'}(\vec{r}')
\left[\int e^{-iE(t-t')}\omega^s(z)q_n^s(z)q_m^s(z)dz\right],
\tag{C11}
\end{equation}
where we took $f^s(E)\equiv\lambda^{-2}\omega^s(z)$. As in conventional QFT, this defines the
singular distribution $\Delta_{r,r'}(t-t',\vec{r}-\vec{r}')$ by
\begin{equation}\label{C12}
\big\{\Psi_r^s(t,\vec{r}),\overline{\Psi}_{r'}^{s'}(t',\vec{r}')\big\}
=\delta_{s,s'}\Delta_{r,r'}(t-t',\vec{r}-\vec{r}').
\tag{C12}
\end{equation}
Using the orthogonality (\ref{A6}) of the spectral polynomials $q_n^s(z)$ and the completeness (\ref{C9b})
of the pair $\{\chi_n^r,\overline{\chi}_m^{r'}\}$, (\ref{C11}) with $t=t'$ becomes
\begin{equation}\label{C13}
\big\{\Psi_r^s(t,\vec{r}),\overline{\Psi}_{r'}^{s'}(t,\vec{r}')\big\}
=\delta_{s,s'}\delta_{r,r'}\delta^3(\vec{r}-\vec{r}').
\tag{C13}
\end{equation}
Eqs.~(\ref{C12}) and~(\ref{C13}) give $\Delta_{r,r'}(0,\vec{r}-\vec{r}')=\delta_{r,r'}\delta^3(\vec{r}-\vec{r}')$.
Moreover, it is straightforward to write
$\{\Psi,\Psi\}=\{\overline{\Psi},\overline{\Psi}\}=0$. Therefore, the canonical conjugate to
the spinor quantum field becomes  $\Pi^s(t,\vec{r})=i\,\overline{\Psi}^s(t,\vec{r})\gamma^0$.

\section{Spinors in SAQFT -- Particles with structure}\label{APPD}

Similar to scalar particles, spinors with structure are associated with spectral polynomials
$\{q_n(z)\}_{n=0}^{\infty}$ that have a mix of continuous and discrete spectra (i.e., its
spectrum contains mass points). They satisfy the following generalized orthogonality
\begin{equation}\label{D1}
\int_0^\infty\omega(z)q_n(z)q_m(z)dz+\sum_{j=0}^{N}\xi_j q_n(z_j)q_m(z_j)=\delta_{n,m},
\tag{D1}
\end{equation}
where $\xi_j$ is the discrete component of the weight function, which is positive definite,
and the mass points $z_j=(E_j^2-\mathcal M^2)/\lambda^2$ with $0\le E_j^2<\mathcal M^2$. The
non-negative integer $N$ is equal to the size of the particle structure minus one (i.e.,
number of mass points minus one). The components of the positive-energy quantum field that
represent the spinor with structure and its conjugate read as follows
\begin{align}\label{D2a}
\Psi_r(t,\vec{r})&=\int_0^\infty dE\,\sqrt{2E}\,e^{-iEt}\left(\sum_{n=0}^{\infty}b_n(z)\chi_n^r(\vec{r})\right)
+\sum_{j=0}^{N}e^{-iE_jt}\left(\sum_{n=0}^{\infty}b_n^j\chi_n^r(\vec{r})\right),\tag{D2a}\\
\overline{\Psi}_r(t,\vec{r})&=\int_0^\infty dE\,\sqrt{2E}\,e^{iEt}\left(\sum_{n=0}^{\infty}b_n^\dagger(z)\overline{\chi}_n^r(\vec{r})\right)
+\sum_{j=0}^{N}e^{iE_jt}\left(\sum_{n=0}^{\infty}b_n^{j\dagger}\overline{\chi}_n^r(\vec{r})\right),\tag{D2b}\label{D2b}
\end{align}
where $b_n^j|\mathrm{phys}\rangle=q_n(z_j)\big[b_0^j|\mathrm{phys}\rangle\big]$ and $r$ stands
for the four spinor components. The discrete structure-annihilation operators
$\{b_0^j\}_{j=0}^{N}$ satisfy the anti-commutation algebra
\begin{equation}\label{D3}
\big\{b_0^i,b_0^{j\dagger}\big\}=\xi_j\,\delta^{i,j},
\tag{D3}
\end{equation}
that complements the continuous relation (\ref{C3}). Moreover, the discrete and continuous
creation/annihilation operators anti-commute. Now, despite that $N$ can assume any
non-negative integer value, stability of the particle decreases significantly (i.e., it decays
rapidly) as $N$ becomes large. The singular two-point function
$\Delta_{r,r'}(t-t',\vec{r}-\vec{r}')$ defined by (\ref{C12}) for structureless particles
becomes
\begin{equation}\label{D4}
i\Delta_{r,r}\left(t-t',\vec{r}-\vec{r}'\right)
=\sum_{n,m}\chi_n^r(\vec{r})\,\overline{\chi}_m^r(\vec{r}')
\left[\int_0^\infty e^{-iE(t-t')}\omega(z)q_n(z)q_m(z)dz
+\sum_{j=0}^{N}e^{-iE_j(t-t')}\xi_j q_n(z_j)q_m(z_j)\right].
\tag{D4}
\end{equation}

\section{Continuous dual Hahn polynomial}\label{APPE}

Our choice of a spectral polynomial associated with the hadrons is the three-parameter
continuous dual Hahn polynomial as follows (see section 9.3 in~\cite{36}):
\begin{equation}\label{E1}
q_n(z)=(-1)^n\sqrt{\frac{(\mu+\sigma)_n(\mu+\tau)_n}{n!(\sigma+\tau)_n}}\;
{}_3F_2\left(\left.\begin{matrix}-n,\mu+i\sqrt{z},\mu-i\sqrt{z}\\ \mu+\sigma,\ \mu+\tau\end{matrix}\right|1\right),
\tag{E1}
\end{equation}
where ${}_3F_2$ is the hypergeometric series and $(x)_n=x(x+1)\cdots(x+n-1)$ is the
Pochhammer symbol (a.k.a.\ the rising/upper factorial). The polynomial parameters are such
that $\mu<0$ and $\mu+\sigma,\mu+\tau$ are positive or a pair of complex conjugates with
positive real parts. The polynomial satisfies a three-term recursion relation with the
following recursion coefficients %(for general $\sigma,\tau$):
\begin{equation}\label{E2}
\alpha_n=(n+\mu+\sigma)(n+\mu+\tau)+n(n+\sigma+\tau-1)-\mu^2,\qquad
\beta_n=\sqrt{(n+\mu+\sigma)(n+\mu+\tau)(n+\sigma+\tau)(n+1)}.
\tag{E2}
\end{equation}
It also satisfies the generalized orthogonality (\ref{D1}) with
\begin{align}\label{E3}
&\omega(z)=\frac{\left|\Gamma(\mu+i\sqrt{z})\Gamma(\sigma+i\sqrt{z})\Gamma(\tau+i\sqrt{z})\big/\Gamma(2i\sqrt{z})\right|^{2}}
{4\pi\,\Gamma(\mu+\sigma)\Gamma(\mu+\tau)\Gamma(\sigma+\tau)\sqrt{z}},
\tag{E3}
\\
& \label{E4}
{\;\xi_j=2\frac{(-1)^j(-\mu-j)}{j!}\,
\frac{(\mu+\sigma)_j(\mu+\tau)_j(2\mu)_j}{(\mu-\sigma+1)_j(\mu-\tau+1)_j}\,
\frac{\Gamma(\sigma-\mu)\Gamma(\tau-\mu)}{\Gamma(\sigma+\tau)\Gamma(1-2\mu)}\;}
\tag{E4}
\\
&\label{E5}
z_j=-(j+\mu)^2,\qquad j=0,1,2,\ldots,N.
\tag{E5}
\end{align}
The non-negative integer $N$ is the largest integer less than $-\mu$. If $N$ is odd/even then
the number of mass points is even/odd and the hadron is a meson/baryon, respectively. To
simplify our model calculation in Section~{\color{red}III}, we took the polynomial parameters $\sigma=\tau$,
making the recursion coefficients
\begin{equation}
\alpha_n=\left(n+\mu+\sigma\right)^{2}+n\left(n+2\sigma-1\right)-\mu^{2},\qquad
\beta_n=\left(n+\mu+\sigma\right)\sqrt{\left(n+1\right)\left(n+2\sigma\right)}.
\tag{E6}
\end{equation}

It is worth noting that in Eq.~(\ref{eq15}) the polynomial (\ref{E1}) is to be
evaluated at the matrix argument
$
\frac{1}{4}J'+m_0{\mathbb I}:=R.
$
Therefore, blind substitution $z\mapsto R$ requires the unpleasant
evaluation of $\sqrt{R}$.
Nonetheless, we can simplify by using the following identity in the
hypergeometric series expansion (\ref{E1}):
\begin{equation}
	\left(\mu+i\sqrt{z}\right)_m
	\left(\mu-i\sqrt{z}\right)_m
	=
	[\mu^2+z][(\mu+1)^2+z][(\mu+2)^2+z]
	\cdots[(\mu+m-1)^2+z].
	\tag{E7}
\end{equation}
Now, in Eq.~(\ref{eq15}) we make use of this result to implement the
substitution $z\mapsto R$ as follows:
\begin{equation}
	\begin{aligned}
		&\left(\mu+i\sqrt{z}\right)_m
		\left(\mu-i\sqrt{z}\right)_m
		\;\longmapsto\\
		&\quad
		\left[\mu^2{\mathbb I}+R\right]\left[(\mu+1)^2{\mathbb I}+R\right]\left[(\mu+2)^2{\mathbb I}+R\right]
		\cdots[(\mu+m-1)^2{\mathbb I}+R].
	\end{aligned}
	\tag{E8}
\end{equation}
A simpler procedure is to use the three-term recursion relation
starting with $q_0={\mathbb I}$ and
\[
q_1=\beta_0^{-1}(R-\alpha_0{\mathbb I}),
\]
then for $n=1,2,3,\ldots$ we obtain the rest as
\begin{equation}
	q_{n+1}
	=
	\beta_n^{-1}
	\left[
	(R-\alpha_n {\mathbb I})q_n
	-\beta_{n-1}q_{n-1}
	\right].
	\tag{E9}
\end{equation}

\section{Evaluation of $d_{m,k;l}$ using Gauss quadrature}\label{APPF}

We multiply both sides of {\eqref{eq14}} by $\hat \omega'(y)p_n(y)$, where $\hat \omega'(y)$ is the combined
weight function $\omega'(y)+\sum_{j=0}^{N'}\xi'_j\delta(y-y_j)$, then integrate over $y$ after
replacing the spectral parameter $z$ by $\frac14 y+m_0$ to obtain
\begin{equation}\label{F1}
{\int_{-\infty}^{\infty}}\hat \omega'(y)\,q_m\!\left(\tfrac14 y+m_0\right)q_k\!\left(\tfrac14 y+m_0\right)p_n(y)\,dy
=+\,d_{m,k;n},
\tag{F1}
\end{equation}
where {the integration range must include the meson mass points $y_j<0$ carried by the delta functions in $\hat\omega'$, and where} 
%{the integration range must contain the meson mass points $y_j<0$ carried by the delta functions in $\hat\omega'$, and where} 
we have used the generalized orthogonality (\ref{D1}) for the spectral polynomials
$\{p_n(y)\}$ whose continuous and discrete weight functions are $\omega'(y)$ and
$\{\xi'_j\}_{j=0}^{N'}$, respectively. To evaluate the integrals in (\ref{F1}), we use Gauss
quadrature integral approximation (see, for example, section 4 of Ref.~\cite{32}). As a
result, we obtain the following
\begin{equation}\label{F2}
d_{m,k;l}\cong\sum_{i=0}^{\mathcal N-1}\mathcal W_i\,
q_m\!\left(\tfrac14\upsilon_i+m_0\right)q_k\!\left(\tfrac14\upsilon_i+m_0\right)p_l\!\left(\upsilon_i\right),
\tag{F2}
\end{equation}
where $\{\mathcal W_i\}$ and $\{\upsilon_i\}$ are the weights and abscissae of the Gauss
quadrature associated with the spectral polynomial $p_l(y)$. The integer $\mathcal N$ is the
order of the quadrature and the approximation in (\ref{F2}) becomes exact if
$\mathcal N\geq \frac12(m+k+l+1)$. If we let $\hat J'$ be the $\mathcal N\times\mathcal N$ submatrix
of $J'$, then $\{\upsilon_i\}_{i=0}^{\mathcal N-1}$ will be its eigenvalues and
$\{V_{r,i}\}_{r=0}^{\mathcal N-1}$ the normalized eigenvectors of $\hat J'$, with
$\mathcal W_i=V_{0,i}^2$. {Using $p_l(\upsilon_i)=V_{l,i}/V_{0,i}$ and substituting into
(\ref{F2})}, we obtain
\begin{equation}\label{F3}
d_{m,k;l}\cong\sum_{i=0}^{\mathcal N-1}\left(V_{0,i}V_{l,i}\right)
q_m\!\left(\tfrac14\upsilon_i+m_0\right)q_k\!\left(\tfrac14\upsilon_i+m_0\right)
:=\left(V\mathcal Q^{m,k}V^{T}\right)_{0,l},
\tag{F3}
\end{equation}
where we have defined the $\mathcal N\times\mathcal N$ diagonal matrices
$\mathcal Q^{m,k}=\mathcal Q^{k,m}$ by their elements that read
\begin{equation}\label{F4}
\left(\mathcal Q^{m,k}\right)_{i,j}:=
q_m\!\left(\tfrac14\upsilon_i+m_0\right)q_k\!\left(\tfrac14\upsilon_i+{m_0}\right)\delta_{i,j}.
\tag{F4}
\end{equation}

If $\mathcal N$ becomes too large then evaluating the normalized eigenvectors of $\hat J'$ needed to compute the
quadrature weights $\{\mathcal W_i\}$ becomes numerically intensive. In that case, we can compute $\{\mathcal W_i\}$ using
only matrix eigenvalues, which is numerically less demanding, as follows. Let $\{\tilde\upsilon_i\}_{i=0}^{\mathcal N-2}$
be the eigenvalues of an $(\mathcal N-1)\times(\mathcal N-1)$ submatrix obtained from $\hat J'$ by deleting the top row
and left column. Then, we can write
\begin{equation}\label{F5}
\mathcal W_i=\prod_{j=0}^{\mathcal N-2}\left(\tilde\upsilon_j-\upsilon_i\right)\Big/\prod_{\substack{j=0\\ j\neq i}}^{\mathcal N-1}\left(\upsilon_j-\upsilon_i\right).
\tag{F5}
\end{equation}
Moreover, %aside from a $\pm$ sign that depends on $r$ and $i$, $(\pm)_{r,i}$, 
we can write the normalized eigenvectors
$\{V_{r,i}\}_{r=0}^{\mathcal N-1}$ of $\hat J'$ as follows:
\begin{equation}\label{F6}
V_{r,i}=
%(\pm)_{r,i}
\operatorname{sgn}p_l(\upsilon_i)
\sqrt{\prod_{j=0}^{\mathcal N-2}\left(\upsilon^{(r)}_j-\upsilon_i\right)\Big/\prod_{\substack{j=0\\ j\neq i}}^{\mathcal N-1}\left(\upsilon_j-\upsilon_i\right)},
\tag{F6}
\end{equation}
where $\{\upsilon_j^{(r)}\}_{j=0}^{\mathcal N-2}$ are the eigenvalues of an $(\mathcal N-1)\times(\mathcal N-1)$ submatrix
of $\hat J'$ obtained by deleting the $r^{\rm th}$ row and $r^{\rm th}$ column. Consequently, we can write
\begin{equation}\label{F7}
p_l(\upsilon_i)=\frac{V_{l,i}}{V_{0,i}}=
%(\pm)_{l,i}
\operatorname{sgn}p_l(\upsilon_i)
\sqrt{\prod_{j=0}^{\mathcal N-2}\left(\upsilon^{(l)}_j-\upsilon_i\right)\Big/\prod_{j=0}^{\mathcal N-2}\left(\upsilon^{(0)}_j-\upsilon_i\right)}.
\tag{F7}
\end{equation}

	\section{Solution of Eq.~(\ref{eq22}) satisfying the asymptotic and stability requirements}\label{APPG}
	
	Matching the interacting and the free meson equations,
	Eqs.~\eqref{eq16} and \eqref{eq18}, reduces the problem to the linear condition \eqref{eq21},
	$\mathrm{Tr}(T_nD_l)=\Delta_{n,l}$, between the vertex function and the connection coefficients of the baryon and
	meson polynomials.
	Three results emerged from the analysis of this condition. First, it has infinitely many solutions, so the vertex
	function is not determined by the algebra alone. Second, the eigenvalues $c_n$ of $\Delta=J'-\tilde J$ only rescale the
	dual-basis solution \eqref{eq24}, so they cannot by themselves produce a vertex function that decays and is stable under
	truncation. Third, both requirements are met by a weighted dual basis, Eqs.~\eqref{G4}--\eqref{G6}, whose weights, like
	$c_n$, are built from the recursion coefficients of the spectral polynomials (Table~\ref{tab1}). For the model channel
	of Table~\ref{tab1}, the resulting vertex function decays super-exponentially in all of its indices. It is stable under
	the truncation to all digits of double precision. It satisfies the defining condition to working precision. An exact
	solution with finite support also exists (item~6 below), which shows explicitly that the requirements single out a
	family of solutions rather than a unique one.
	
	Throughout this appendix, $N$ denotes the truncation order, so that all indices run over $n,m,k,l=0,1,\dots,N$, and
	$T_n^{[N]}$ denotes $T_n$ computed at truncation $N$ whenever the dependence on $N$ matters. Unless stated
	otherwise, the model parameters are those of Table~\ref{tab1} with $\kappa=1$, and all computations use exact
	connection coefficients and 160-digit arithmetic.
	
	\subsection*{G1.  Insufficiency of the choice of $\Delta$ alone}
	Let $G^{(0)}_{n,m}=\mathrm{Tr}(\hat D_n\hat D_m)$ and $C=\mathrm{diag}(c_n)$. Equation~\eqref{eq23} then reads
	$G=C^{-1/2}G^{(0)}C^{-1/2}$, so that $G^{-1}=C^{1/2}\big(G^{(0)}\big)^{-1}C^{1/2}$, and Eq.~\eqref{eq24} becomes
	\begin{equation}\label{G1}
		\hat T_n=c_n\,X_n(N),\qquad X_n(N)=\sum_{m=0}^{N}\big[\big(G^{(0)}\big)^{-1}\big]_{n,m}\hat D_m .
		\tag{G1}
	\end{equation}
	The matrices $X_n(N)$ are independent of $\{c_n\}$. Consequently, for any choice of $\{c_n\}$, the dependence of
	$(\hat T_n)_{i,j}$ on $i$, $j$ and $N$ is entirely that of $X_n(N)$; the eigenvalues $c_n$ control only the decay in
	$n$. For the parameters of Table~\ref{tab1}, $X_n(N)$ is not stable under changes of $N$
	[Fig.~\ref{FigG2}(b)].
	
\subsection*{G2.  Weighted dual basis}
	For each $n$, Eq.~\eqref{eq22} is an underdetermined linear system for the elements of $\hat T_n$ and therefore has
	infinitely many solutions. Equation~\eqref{eq24} selects the one of minimal Frobenius norm. We select instead the
	solution of minimal \emph{weighted} norm,
	\begin{equation}\label{G2}
		\min_{\hat T_n}\;\sum_{i,j=0}^{N}\frac{(\hat T_n)_{i,j}^2}{\omega_i\omega_j}
		\qquad\text{subject to}\qquad
		\sum_{i,j=0}^{N}(\hat T_n)_{i,j}(\hat D_l)_{i,j}=c_n\delta_{n,l},\quad l=0,1,\dots,N,
		\tag{G2}
	\end{equation}
	where the weights $\omega_i$ are positive. Introducing Lagrange multipliers $\lambda_{n,l}$, the stationarity
	condition gives
	\begin{equation}\label{G3}
		(\hat T_n)_{i,j}=\omega_i\omega_j\sum_{l=0}^{N}\lambda_{n,l}(\hat D_l)_{i,j}.
		\tag{G3}
	\end{equation}
	Substituting Eq.~\eqref{G3} into the constraints yields $\sum_{l}\lambda_{n,l}G_{l,m}=c_n\delta_{n,m}$, where $G$ is the
	weighted Gram matrix
	\begin{equation}\label{G4}
		G_{n,m}=\sum_{i,j=0}^{N}\omega_i\omega_j(\hat D_n)_{i,j}(\hat D_m)_{i,j}.
		\tag{G4}
	\end{equation}
	Since the $\hat D_m$ are linearly independent and $\omega_i>0$, $G$ is positive definite. Hence
	$\lambda_{n,l}=c_n(G^{-1})_{n,l}$, and
	\begin{equation}\label{G5}
		(\hat T_n)_{i,j}=c_n\,\omega_i\omega_j\sum_{m=0}^{N}\big(G^{-1}\big)_{n,m}(\hat D_m)_{i,j},
		\tag{G5}
	\end{equation}
	which satisfies Eq.~\eqref{eq22} exactly. For $\omega_i=1$, and after the rescaling $G_{n,m}\to G_{n,m}/\sqrt{c_nc_m}$,
	Eqs.~\eqref{G4} and~\eqref{G5} reduce to Eqs.~\eqref{eq23} and~\eqref{eq24}, respectively.
	
	For a non-diagonal $\Delta$, the same steps applied directly to Eq.~\eqref{eq21} give $\lambda G=\Delta$, that is,
	\begin{equation}\label{G6}
		(T_n)_{i,j}=\omega_i\omega_j\sum_{m=0}^{N}\big(\Delta G^{-1}\big)_{n,m}(D_m)_{i,j},
		\tag{G6}
	\end{equation}
	where $G$ is given by Eq.~\eqref{G4} with $\hat D_m$ replaced by $D_m$. This form requires no diagonalization of
	$\Delta$, which is advantageous because the eigenvectors of a truncated non-diagonal $\Delta$ depend on $N$. For
	$\Delta=\mathrm{diag}(c_n)$, Eq.~\eqref{G6} coincides with Eq.~\eqref{G5}.
	
\subsection*{G3.  Choice of $c_n$ and $\omega_i$}
	We take $\Delta$ diagonal, i.e., $\tilde J=J'-\mathrm{diag}(c_n)$, so that $\Omega=\mathbb{I}$, $\hat T_n=T_n$ and
	$\hat D_l=D_l$. Following Table~\ref{tab1}, we choose
	\begin{align}
		c_n&=\frac{\kappa}{\prod_{m=0}^{n-1}\beta_m}
		=\frac{\kappa}{\sqrt{n!\,(\mu+\sigma)_n(\mu+\tau)_n(\sigma+\tau)_n}}
		=\kappa\,\frac{\Gamma(\mu+\sigma)}{\Gamma(n+\mu+\sigma)}\sqrt{\frac{\Gamma(2\sigma)}{\Gamma(n+1)\Gamma(n+2\sigma)}},
		\label{G7}\tag{G7}\\
		\omega_i&=\frac{1}{\prod_{m=0}^{i-1}\beta'_m}
		=\frac{1}{\sqrt{i!\,(\mu'+\sigma')_i(\mu'+\tau')_i(\sigma'+\tau')_i}}
		=\frac{\Gamma(\mu'+\sigma')}{\Gamma(i+\mu'+\sigma')}\sqrt{\frac{\Gamma(2\sigma')}{\Gamma(i+1)\Gamma(i+2\sigma')}},
		\label{G8}\tag{G8}
	\end{align}
	where $\beta_m$ and $\beta'_m$ are the recursion coefficients of the baryon and meson polynomials, respectively, and the
	last forms follow from Eq.~(E6) with $\sigma=\tau$ and $\sigma'=\tau'$. For $\kappa>0$, $\Delta$ is positive definite and
	$c_n\to0$ as $n\to\infty$ (for Table~\ref{tab1}, $c_1=0.8165$, $c_2=0.1455$ and $c_{10}=7.86\times10^{-15}$). The
	weights~\eqref{G8} act on the baryon indices $i,j$ and suppress the high baryon modes, whose connection coefficients grow
	with the index [item~5(iii)]; this produces both the decay of $T_n$ in $m,k$ and its stability under changes of $N$.
	The decay in $n$ is produced by $c_n$.
	
\subsection*{G4.  Verification}
	Figure~\ref{FigG1} shows $R_{n,m}=|(T_n)_{m,m}/(T_n)_{0,0}|$ for $n=0,1,2$ and $n=N-1$ at $N=20$. For $n=0,1,2$, the
	diagonal elements decrease monotonically, by about 74 orders of magnitude between $m=0$ and $m=20$. For $n=N-1$, the
	element $(T_n)_{0,0}$ is not dominant, because $T_n$ couples mainly to modes with $m+k\approx n$; accordingly,
	$R_{N-1,m}$ first exceeds unity (reaching $4\times10^{4}$ at $m=9$), but it also decays to zero as $m$ approaches $N$.
	
	Stability must be tested by varying the truncation order itself. In Fig.~\ref{FigG2}(a) we therefore plot
	\begin{equation*}
		S_{n,N}=\Big|\big(T_n^{[N]}\big)_{n,n}\big/\big(T_n^{[N_{\rm ini}]}\big)_{n,n}\Big|,\qquad
		N=N_{\rm ini},\dots,N_{\rm fin},
	\end{equation*}
	with $N_{\rm ini}=8$ and $N_{\rm fin}=34$. (By contrast, the ratio $|(T_n)_{m,m}/(T_n)_{N_{\rm ini},N_{\rm ini}}|$
	at a single truncation would probe the decay in $m$, not the stability.) For $n=0,1,2$, $S_{n,N}$ is constant to
	within $7\times10^{-9}$; for example, $(T_0)_{0,0}=0.9834318331$ for every $N$ between $9$ and $34$. For
	$n=N_{\rm ini}-1=7$, whose element is affected by the truncation edge at small $N$, $S_{n,N}$ settles to a constant
	for $N\ge15$ (to $10^{-4}$) and is constant to ten digits from $N=18$ on. Figure~\ref{FigG2}(b) shows the largest
	elementwise relative change of the leading $9\times9$ blocks of $T_0,\dots,T_3$ when $N$ is increased by one. This is
	a stringent test, since it includes the smallest elements of these blocks (of order $10^{-23}$--$10^{-21}$), which feel the
	truncation edge longest. With the weights~\eqref{G8}, the change is of order $10$--$10^{3}$ up to $N=16$, then falls
	rapidly and reaches the double-precision floor at $N=24$. For the unweighted solution~\eqref{eq24} it stays between
	$1$ and $10^{3}$ for all $N$ up to $34$, and even $(T_0)_{0,0}$ wanders between $0.77$ and $0.90$ for
	$N=9,\dots,20$. The same behaviour was found for the parameter set
	$\{\mu,\sigma,\mu',\sigma'\}=\{-2.7,4,-1.6,3\}$ with $m_0=-2$, for which the weighted blocks reach the floor at
	$N=25$.
	
	\begin{figure}[h]
		\centering
		\includegraphics[width=0.62\textwidth]{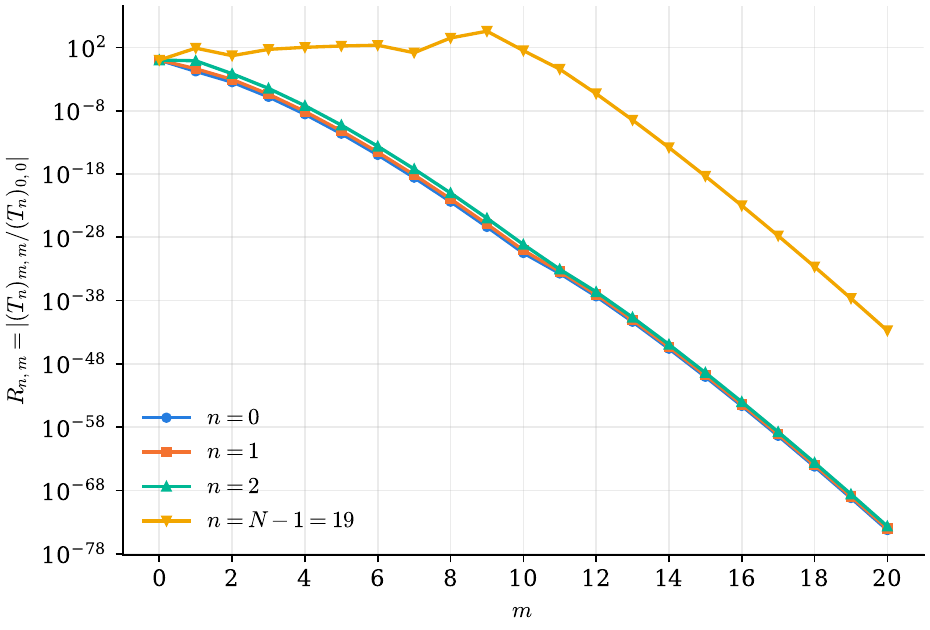}
		\caption{Asymptotic requirement: $R_{n,m}=|(T_n)_{m,m}/(T_n)_{0,0}|$ versus $m$ for $n=0,1,2$ and $N-1$ at
			truncation $N=20$ (parameters of Table~\ref{tab1}, $\kappa=1$; weighted dual basis~\eqref{G5} with
			Eqs.~\eqref{G7} and~\eqref{G8}).}
		\label{FigG1}
	\end{figure}
	
	\begin{figure}[h]
		\centering
		\includegraphics[width=\textwidth]{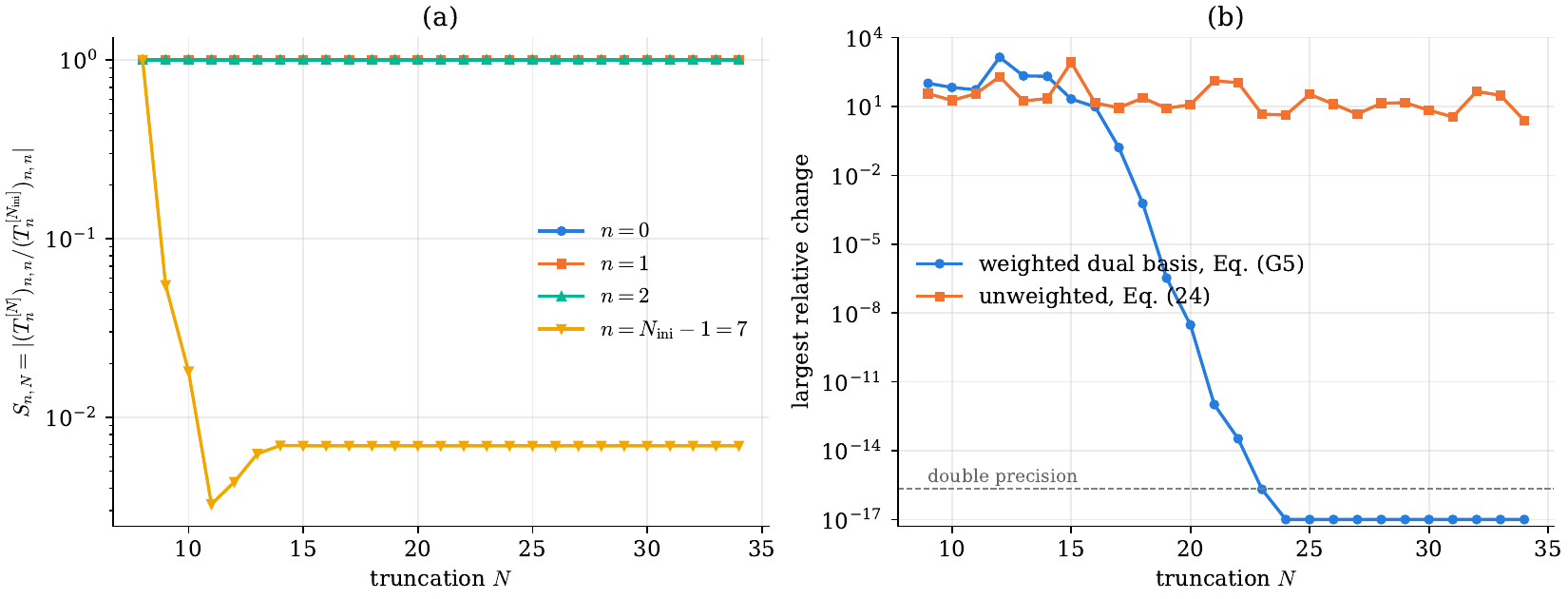}
		\caption{Stability requirement. (a) $S_{n,N}=|(T_n^{[N]})_{n,n}/(T_n^{[N_{\rm ini}]})_{n,n}|$ versus the truncation
			$N$ for $n=0,1,2$ and $N_{\rm ini}-1$ ($N_{\rm ini}=8$, $N_{\rm fin}=34$); the curves for $n=0,1,2$ coincide at
			unity. (b) Largest elementwise relative change of the leading $9\times9$ blocks of $T_0,\dots,T_3$ from $N-1$ to
			$N$, for the weighted dual basis~\eqref{G5} and for the unweighted solution~\eqref{eq24}; changes below
			$10^{-17}$ (identical doubles) are plotted at $10^{-17}$.}
		\label{FigG2}
	\end{figure}
	
	\subsection*{G5.  Explicit vertex matrices}
	To illustrate the structure of the solution, Figure~\ref{FigT} lists the top-left $5\times5$ blocks of $T_0$,
	$T_1$, $T_2$, $T_3$, $T_4$ and $T_{10}$, obtained from Eq.~\eqref{G5} with $c_n$ and $\omega_i$ given by
	Eqs.~\eqref{G7} and~\eqref{G8}. Rows are labelled by $m$ and columns by $k$ ($m,k=0,\dots,4$); all matrices are
	symmetric, and since $T_n\propto\kappa$, other values of $\kappa$ merely rescale every entry. The relation
	$\mathrm{Tr}(T_nD_l)=c_n\delta_{n,l}$ holds to working precision (relative residual below $10^{-156}$). The
	$5\times5$ blocks of $T_0$, $T_1$ and $T_2$ obtained with $N=24$, $30$, $36$ and $40$ agree in all 35 stored
	significant digits, and those of $T_3$, $T_4$ and $T_{10}$ agree to all digits of double precision; they are
	therefore fully converged.
	
%	\begin{figure}[H]
%		\centering
%		\includegraphics[width=\textwidth]{fig_G3_Tblocks_heatmaps-2}
%		\caption{$\log_{10}|(T_n)_{m,k}|$ for $n=0,1,2,3,4$ and $10$, $m,k=0,\dots,14$ (parameters of Table~\ref{tab1},
%			$\kappa=1$; weighted dual basis~\eqref{G5} with Eqs.~\eqref{G7} and~\eqref{G8}; truncation $N=36$). Each panel has
%			its own colour scale.}
%		\label{FigG3}
%	\end{figure}

\begin{figure}[ht]
	\centering
	\includegraphics[width=\textwidth]{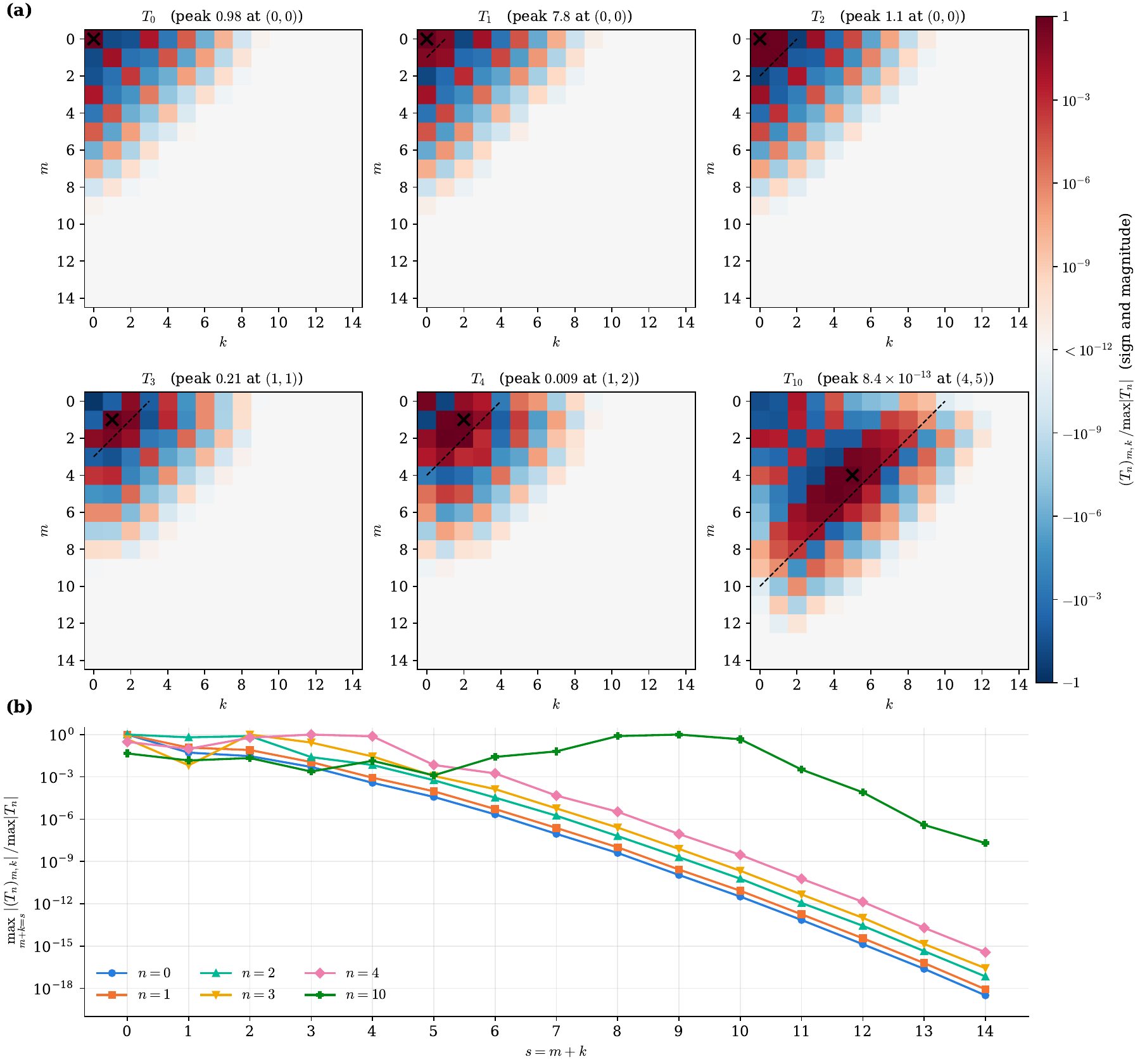}
	\caption{Where the coupling lives in $T_n$, $n=0,1,2,3,4,10$, over $m,k=0,\dots,14$ (parameters of Table~\ref{tab1},
		$\kappa=1$; weighted dual basis~\eqref{G5} with Eqs.~\eqref{G7} and~\eqref{G8}; truncation $N=36$).
		(a) Elements normalized to the largest one, $(T_n)_{m,k}/\max|T_n|$, on a common signed logarithmic scale: the colour
		gives the sign, its depth the magnitude, and entries more than 12 orders of magnitude below the peak are left white.
		The cross marks the largest element and the dashed line is $m+k=n$. (b) Anti-diagonal profiles
		$\max_{m+k=s}|(T_n)_{m,k}|/\max|T_n|$ versus $s=m+k$.}
	\label{FigG3}
\end{figure}
	
%	Figure~\ref{FigG3} displays $\log_{10}|(T_n)_{m,k}|$ for all six matrices of Fig.~\ref{FigT} over $m,k=0,\dots,14$, and
%	Fig.~\ref{FigG4} shows the diagonal elements $|(T_n)_{m,m}|$ and the first-row elements $|(T_n)_{0,k}|$ of the same
%	matrices. These entries were computed with $N=36$ and agree element by element with those obtained with $N=30$ to a
%	relative accuracy better than $3\times10^{-7}$. The window is restricted to $15\times15$ because, beyond
%	$m,k\approx15$, the smallest entries (below $10^{-50}$) still depend on $N$, a truncation-edge effect. These results
%	lead to the following observations.

Figure~\ref{FigG3}(a) maps, for all six matrices of Fig.~\ref{FigT} and $m,k=0,\dots,14$, the sign of each element
and its size relative to the largest element of the same matrix, on a scale common to all panels, so that the region in
which each $T_n$ is significant can be compared directly; Fig.~\ref{FigG3}(b) condenses each map into its profile
along the anti-diagonals $m+k=s$. Figure~\ref{FigG4} complements this with
the absolute values of the diagonal elements $|(T_n)_{m,m}|$ and the first-row elements $|(T_n)_{0,k}|$ of the same
matrices. These entries were computed with $N=36$ and agree element by element with those obtained with $N=30$ to a
relative accuracy better than $3\times10^{-7}$. The window is restricted to $15\times15$ because, beyond
$m,k\approx15$, the smallest entries (below $10^{-50}$) still depend on $N$, a truncation-edge effect. These results
lead to the following observations.

	\begin{enumerate}
%		\item[(i)] \emph{Localization at low modes.} For $n=0,1,2$, the dominant element is $(T_n)_{0,0}$, i.e., the coupling is
%		carried by the lowest baryon modes; for $n=3$ and $4$ it moves to $(1,1)$ and $(1,2)$, respectively. Away from the
%		dominant element, the magnitudes decrease steadily in both $m$ and $k$, and the level lines in Fig.~\ref{FigG3} are
%		close to anti-diagonals: $|(T_n)_{m,k}|$ depends mainly on $m+k$.
		
		\item[(i)] \emph{Localization at low modes.} For $n=0,1,2$, the dominant element is $(T_n)_{0,0}$, i.e., the coupling is
		carried by the lowest baryon modes; for $n=3$ and $4$ it moves to $(1,1)$ and $(1,2)$, respectively. Away from the
		dominant element, the magnitudes decrease steadily in both $m$ and $k$, and for $n\le4$ every element with
		$m+k\ge13$ lies more than 12 orders of magnitude below the peak [white region in Fig.~\ref{FigG3}(a)]. The
		magnitude depends mainly on $m+k$: for $n\le2$ the anti-diagonal profiles fall by 17--19 orders of magnitude between
		$s=0$ and $s=14$ [Fig.~\ref{FigG3}(b)], whereas along a given anti-diagonal the magnitudes vary by at most 4.4 orders
		(6.6 for $n=3,4$). Outside the dominant block the signs largely alternate from one mode to the next.
		
		\item[(ii)] \emph{Factorial decay.} Along the first row of $T_0$, the ratio of consecutive entries grows steadily
		($\approx32,45,59,75$ for $k=6,\dots,9$), and the diagonal falls by about 48 orders of magnitude between $m=0$ and
		$m=14$ (Fig.~\ref{FigG4}). This rate is inherited from the factor $\omega_m\omega_k$ in Eq.~\eqref{G5}.

		\item[(iii)] \emph{Algebraic growth of the connection coefficients.} The lowest meson mass point $y_0=-\mu'^2$ is mapped
		to $z_*=m_0-\tfrac14\mu'^2=-8.5625$, which lies outside the baryon spectrum and where
		$|q_m(z_*)|\sim m^{\sqrt{-z_*}-1/2}$. Hence
		\begin{equation*}
			|d_{m,k;l}|\sim C_l\,(mk)^{a},\qquad a=\sqrt{\tfrac14\mu'^2-m_0}-\tfrac12\approx2.43,
		\end{equation*}
		as verified numerically up to $m=800$. The products $\Gamma_{n;m,k}\,d_{m,k;l}$ therefore decay super-exponentially,
		and the series~\eqref{eq17} converges absolutely with a wide margin. Any admissible vertex function with power-law
		decay, $\Gamma_{n;m,k}\sim C_n(mk)^{-p}$, would require $p>a+1\approx3.43$.

		\item[(iv)] \emph{Dependence on $n$.} For $m\gtrsim5$, the diagonals of all six matrices in Fig.~\ref{FigG4} are
		nearly parallel (each falls by $36.8$--$37.2$ orders of magnitude between $m=5$ and $m=14$), as expected from
		Eq.~\eqref{G5}, in which $c_n$ multiplies $T_n$ as a whole. Since $c_1=1/\beta_0=0.8165$ and
		$c_2=1/(\beta_0\beta_1)=0.1455$, the matrices $T_1$ and $T_2$ are not smaller than $T_0$: their largest elements are
		$7.8$ and $1.1$ times that of $T_0$.

%		\item[(v)] \emph{Shift to higher modes.} For larger $n$, the coupling moves to higher baryon modes. The largest element
%		of $T_{10}$, of magnitude $8.4\times10^{-13}$ (compared with $c_{10}=7.86\times10^{-15}$), lies at $(m,k)=(4,5)$,
%		close to $m+k\approx n$. Accordingly, the $5\times5$ block of $T_{10}$ in Fig.~\ref{FigT} grows towards its
%		lower-right corner, which borders this dominant region (cf.\ item~4).

\item[(v)] \emph{Shift to higher modes.} For larger $n$, the coupling moves to higher baryon modes. The largest element
of $T_{10}$, of magnitude $8.4\times10^{-13}$ (compared with $c_{10}=7.86\times10^{-15}$), lies at $(m,k)=(4,5)$,
close to $m+k\approx n$, and the anti-diagonal profile of $T_{10}$ in Fig.~\ref{FigG3}(b) peaks at $s=9$ and stays
within one order of magnitude of the peak for $s=8,\dots,10$. Accordingly, the $5\times5$ block of $T_{10}$ in Fig.~\ref{FigT} grows towards its
lower-right corner, which borders this dominant region (cf.\ item~4).
	\end{enumerate}
	
	\begin{figure}[H]
		\centering
		\includegraphics[width=\textwidth]{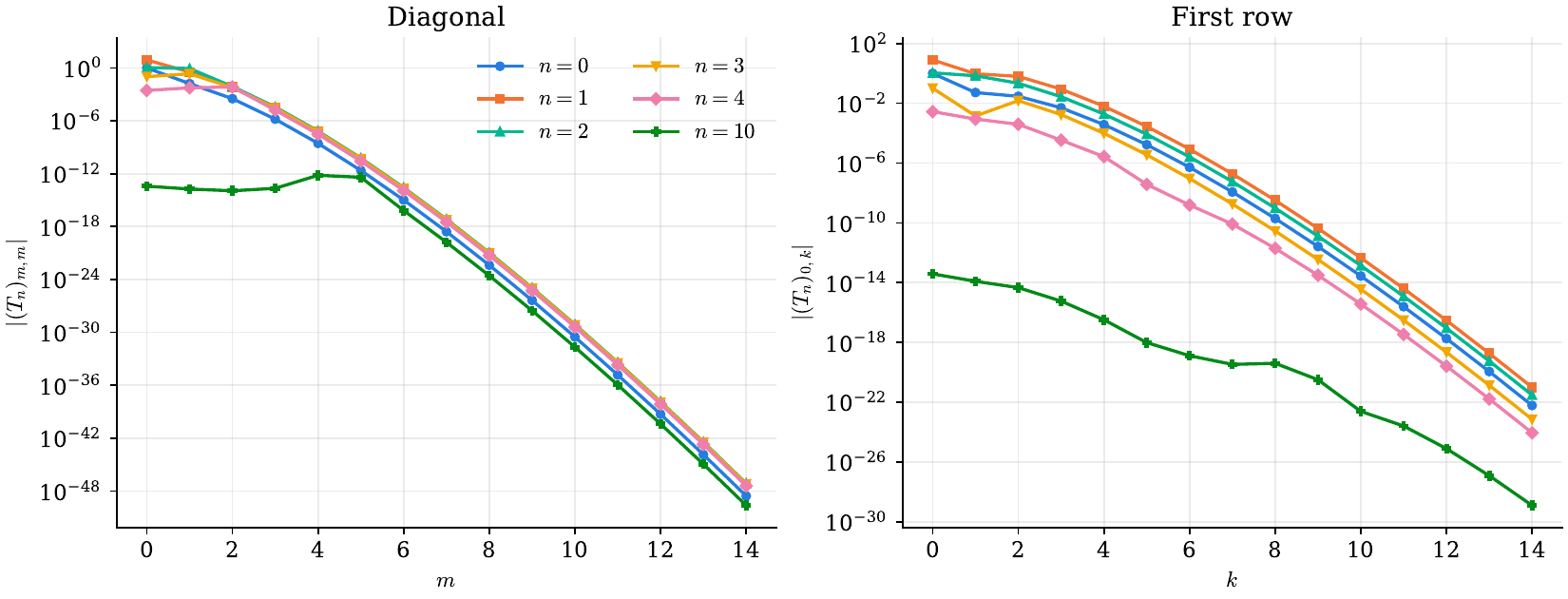}
		\caption{Diagonal elements $|(T_n)_{m,m}|$ (left) and first-row elements $|(T_n)_{0,k}|$ (right) of the matrices
			shown in Fig.~\ref{FigG3}.}
		\label{FigG4}
	\end{figure}
	
	\subsection*{G6. Non-uniqueness: an exact solution with finite support}
	The solution of Eq.~\eqref{eq21} satisfying both requirements is not unique. Since $q_0=1$, the elements
	$A_{k,l}:=(D_l)_{0,k}=d_{0,k;l}$ vanish for $l>k$, and
	\begin{equation*}
		A_{k,k}=\frac{\prod_{m=0}^{k-1}\beta'_m}{4^k\prod_{m=0}^{k-1}\beta_m}\neq0 .
	\end{equation*}
	Hence $A$ is lower triangular and invertible. Define $t_{n,k}=\sum_l\Delta_{n,l}(A^{-1})_{l,k}$ and set
	\begin{equation*}
		(T_n)_{0,0}=t_{n,0},\qquad (T_n)_{0,k}=(T_n)_{k,0}=\tfrac12\,t_{n,k}\quad(k\ge1),
	\end{equation*}
	with all other elements equal to zero. Then $\mathrm{Tr}(T_nD_l)=\sum_k t_{n,k}A_{k,l}=\Delta_{n,l}$ exactly for all
	$l$, and, since $\Delta$ is tridiagonal, $t_{n,k}=0$ for $k>n+1$. This solution is the expansion of
	$\sum_l\Delta_{n,l}\,p_l\big(4(z-m_0)\big)$ in the baryon basis $\{q_k(z)\}$. It has finite support, is strictly
	independent of $N$ for $N\ge n+1$, and, with $c_n$ given by Eq.~\eqref{G7}, its largest element is of order unity for
	$n\le3$ (at most $8.2$, at $n=1$) and falls to $10^{-23}$ at $n=20$. Because it differs from the weighted
	solution~\eqref{G5}, the two requirements single out a family of admissible vertex functions rather than a unique one;
	the final selection is physical input.
	
	\subsection*{G7. Numerical practice}
	The Gram matrix~\eqref{G4} is severely ill conditioned ($\mathrm{cond}\,G=5\times10^{25}$ for Table~\ref{tab1} and
	$4\times10^{28}$ for the second parameter set of item~4, at $N=16$). This is almost entirely a scale effect: after the
	diagonal equilibration $\bar G=EGE$, with $E=\mathrm{diag}(G_{n,n}^{-1/2})$, the condition number drops to $1.1\times10^{3}$
	and $10$, respectively. We therefore solve the equilibrated system, evaluate the gamma functions in logarithmic form, and
	use extended-precision arithmetic. 

\end{document}